\documentclass[a4paper,12pt]{article}

\usepackage[T1]{fontenc}
\usepackage{lmodern}
\usepackage[margin=2.5cm]{geometry}
\usepackage{amsmath,amsthm,amssymb}
\usepackage[square,numbers,sort]{natbib}

\newtheorem{theorem}{Theorem}[section]
\newtheorem{lemma}[theorem]{Lemma}
\newtheorem{proposition}[theorem]{Proposition}
\newtheorem{corollary}[theorem]{Corollary}
\theoremstyle{definition}
\newtheorem{example}[theorem]{Example}

\newtheorem{definition}[theorem]{Definition}

\newcommand{\F}{\mathbb F}
\newcommand{\Tr}{\operatorname{Tr}}
\newcommand{\GL}{\operatorname{GL}}
\newcommand{\rk}{\operatorname{rk}}
\newcommand{\rad}{\operatorname{rad}}
\newcommand{\Span}{\operatorname{span}}
\newcommand{\Gal}{\operatorname{Gal}}
\newcommand{\Sp}{\operatorname{Sp}}

\usepackage{authblk}

\begin{document}
\title{Equivalence of Quantum Rank-Metric Codes\\
from Gabidulin Spaces and Paired Twists}
\author[1]{Ryutaroh Matsumoto}
\author[2]{Ferruh \"Ozbudak}
\affil[1]{Institute of Science Tokyo, Tokyo, Japan\\
\texttt{ryutaroh@ict.e.titech.ac.jp}}
\affil[2]{Faculty of Engineering and Natural Sciences, Sabanc{\i} University,
Istanbul, T\"urkiye\\\texttt{ferruh.ozbudak@sabanciuniv.edu}}
\date{30 December 2026}
\maketitle
\begin{abstract}
Two optimal quantum rank-metric codes may have classically equivalent
check spaces without being equivalent under Clifford operations that
preserve the rank of every Pauli error. For at least two layers we
determine all the induced maps on the error labels. For square layouts
we classify the isotropic check spaces in the classical orbit of a
step-one Gabidulin code of dimension $\ell$ over the extension field.
The criterion involves a symmetric form on the output of the polynomial
and an alternating form on its input. We give asymptotic formulas for the
number of classes with a fixed scaled trace form on the output, and,
for $\ell\ge2$, with both bases free. For binary $[[32,16]]_2$ codes
of rank distance three, the isotropic members of the classical
orbits of steps one and three give $3\,815$ rank-Clifford classes
per orbit. For rectangular layouts we construct additive checks
from two blocks of $\ell$ coefficients each. If the first block is
$a$, the second is $\eta\tau(a)A$, where $\eta$ is the twist,
$\tau$ is a field automorphism and $A$ is the mixing matrix.
Suppose the twist norm has degree greater than $\ell$ over the
input field. In the unweighted step-one family in characteristic
two with fixed $\tau$, classical and rank-Clifford equivalence
then coincide. Both hold precisely when one Frobenius power carries
the twist norm and the mixing matrix to their respective counterparts.
For $[[50,10]]_8$ codes of rank distance three in our example, the two choices of
$\tau$ give disjoint sets of $560\,336$ classes each, hence
$1\,120\,672$ classes in all.

  \medskip\noindent
  \textbf{Keywords:} quantum rank-metric codes; stacked quantum memory;
  stabilizer codes; rank isometries; Gabidulin codes; additive MRD codes.

  \smallskip\noindent
  \textbf{2020 Mathematics Subject Classification:} 81P73, 94B05, 15A63,
  11T71.
\end{abstract}

\section{Introduction}
Let $q=p^e$ with $p$ prime. Consider a $q$-ary stacked quantum
memory with $m$ cells and $n$ layers
\citep{delfosse24stack,matsumoto26}. Each cell holds one
$q$-dimensional qudit in each layer. A Pauli error is given, up to a scalar, by its
label matrix
\[
 A=(X\mid Z)\in V=\F_q^{n\times 2m},
\]
whose $i$-th row describes the error on the $i$-th layer. The rank of
$A$ measures the extent of certain correlated faults. The binary label
matrices and their rank are used in \citep{nizuka26isita}, and for
prime powers we use the labels and commutators of
\citep[Section~2]{matsumoto26}. Two Pauli errors with labels $A$ and
$B$ commute if and only if $[A,B]=0$, where
\[
 [A,B]=\Tr_{q/p}\,\mathrm{tr}(AJB^T),\qquad
 J=\begin{pmatrix}0&I_m\\-I_m&0\end{pmatrix}.
\]
The \emph{check space} of a stabilizer code is an additive subgroup
$C\subseteq V$ with $C\subseteq C^\perp$, where $\perp$ denotes
orthogonality with respect to $[\ ,\ ]$. A choice of compatible
phases for the checks determines the code. Different choices give
Pauli-equivalent codes. For $C\subsetneq C^\perp$, the
\emph{rank distance} of the code is
\[
 d_R=\min\{\rk A:A\in C^\perp\setminus C\}.
\]
For $n\le2m$ and $1\le\ell<n/2$, the row bound for a code of
dimension $K>1$ and rank distance $\ell+1$ is
$\log_q K\le m(n-2\ell)$ \citep[Theorem~3.3]{matsumoto26}.
Kim et al.\ \citep[Proposition~III.2, (18)]{kim26} proved the row
bound for stabilizer codes encoding a positive integral number of qudits.
We call a code attaining this bound \emph{optimal}.
For stabilizer codes with nonzero checks, equality holds precisely
when the check space
is an additive maximum rank distance (MRD) code
\citep[Theorem~3.11]{matsumoto26}. In particular, the constructions
in \citep[Section~5]{matsumoto26} give optimal Gabidulin and
single-twist checks. We ask how many inequivalent quantum codes
arise from a single classical equivalence class of checks.

We distinguish equivalence of matrix codes from equivalence of
extension-field vector codes \citep{berger03,morrison14}.
Two check spaces are
\emph{classically equivalent} if a rank-distance isometry of the
whole matrix space $V$ takes one onto the other. Since both spaces
are additive, we may subtract the image of zero. For $n,2m\ge2$
the resulting maps have the form
\[
 A\longmapsto LA^\sigma R,\qquad L\in\GL_n(q),\quad R\in\GL_{2m}(q),
 \quad\sigma\in\Gal(\F_q/\F_p),
\]
possibly followed by transposition when $n=2m$ \citep{seguins15}.
We use this ambient equivalence throughout.

Two stabilizer codes are \emph{rank-Clifford equivalent} if a
Clifford operation maps one coding space onto the other and preserves
the rank of every Pauli label. We allow operations on the whole
memory, including operations that mix layers. They must also preserve
the commutator. By Theorem~\ref{thm:group}, for $n,2m\ge2$ the
induced maps on labels are precisely
\[
 A\longmapsto LA^\sigma R,\qquad L^TL=\lambda I_n,\qquad
 RJR^T=\lambda^{-1}J,\qquad\lambda\in\F_q^* .
\]
Thus rank-Clifford equivalence implies classical equivalence of
the check spaces. The converse fails even for binary codes. In
Section~\ref{sec:finite} we exhibit $3815$ rank-Clifford classes
in a single classical orbit. All have the same rank distributions
for their check spaces and their duals.

For an MRD construction one must first determine which classical
orbits contain isotropic spaces. One can then ask how the isotropic
members of each orbit split into rank-Clifford classes. We consider
four questions.
\begin{itemize}
\item[(Q1)] Which Clifford operations preserve the rank of every Pauli label?
\item[(Q2)] Within one classical orbit, how can we distinguish the
rank-Clifford classes and how many are there?
\item[(Q3)] When do different MRD constructions give disjoint sets
of rank-Clifford classes?
\item[(Q4)] On which families do the two equivalences coincide?
\end{itemize}

The classical automorphism groups of Gabidulin codes and twisted
Gabidulin codes have been studied in
\citep{berger03,morrison14,liebhold16,nebe16,sheekey16}.
Schmidt and Zhou \citep{schmidtzhou17} study projected Gabidulin
codes as the evaluation subspace varies and give a lower bound on
the number of classes. The group acting on the subspaces in
\citep[Theorem~3.1 of the preprint]{schmidtzhou17} consists of
scalar multiplications and powers of the $q$-Frobenius. In our
setting, an automorphism acting nontrivially on $\F_q$ may merge
orbits of this group. Chen, Hu and Ma
\citep[Proposition~4.3 and Theorem~C]{chenhuma26} study optimal
rank-metric codes with rank-locality from Drinfeld modules. They
give an equivalence criterion for invertible left and right
multiplication over $\F_q$ and asymptotic bounds for the number of
classes as the extension degree varies. In (Q2) we fix one classical
orbit and count the rank-Clifford classes of its isotropic members.

A related restriction on the group occurs for self-dual matrix codes
\citep{morrison15,nebe16,otal18}. For the symmetric pairing
$\mathrm{tr}(AB^T)$, two orthogonal similitudes give a map
commuting with duality \citep{morrison15}. They preserve the pairing
itself precisely when their multipliers are reciprocal. For the
traced Pauli commutator the right factor is instead a similitude
of the alternating form $J$.

For qubits with the usual Hamming weight, permuting qubits and
applying single-qubit Clifford operations gives local Clifford
equivalence up to a qubit permutation \citep{calderbank98,pllaha20}.
Each invertible binary map on a single pair of coordinates preserves
its alternating form since $\GL_2(2)=\Sp_2(2)$.
Preserving $\rk X$ and $\rk Z$ separately need not preserve
$\rk(X\mid Z)$. The binary change of basis in
\citep[Proposition~III.4(iii)]{kim26} lowers $d_R$ from $2$ to $1$.
Applying the same $\F_q$-linear symplectic map on every layer
preserves rank by common right multiplication. The symplectic shear
in \citep[proof of Corollary~6.2]{matsumoto26} is one such map. Over a
nonprime field the label action of a Clifford gate may be only
$\F_p$-linear. Repeating such a gate on every layer can lower the
distance \citep[Lemma~2.1 and Example~2.2]{matsumoto26}.

A related question is how
equivalent classical codes can have different hulls and hence give
different entanglement requirements
\citep{chen23,luo24,anderson24}. For vector rank-metric codes,
Ho and Johnsen \citep{hojohnsen26} study hull variation and
Ho \citep{ho26} treats Hermitian hulls and self-orthogonal
generalized Gabidulin codes. See also \citep{abdukhalikov26}
for hull variation in the symplectic setting. Here the transformation
of the ambient space must preserve the traced commutator itself.

Our main contributions are the following.
\begin{enumerate}
\item \emph{The group.} Theorem~\ref{thm:group} answers (Q1) by
\eqref{eq:group}. In particular, even in the square case no
rank-preserving Clifford operation interchanges the two matrix
factors.
\end{enumerate}

\paragraph{Gabidulin codes with square label matrices.}
Let $n=2m$, $1\le\ell<m$ and $E=\F_{q^n}$. For a positive integer
$a$ relatively prime to $n$, the Gabidulin code of dimension $\ell$
over $E$ and Frobenius step $a$ consists of the maps
\[
 f(x)=\sum_{i=0}^{\ell-1}a_ix^{q^{ai}},\qquad a_0,\ldots,a_{\ell-1}\in E
\]
from $E$ to $E$ \citep{delsarte78,gabidulin85,kshevetskiy05}.
Choose an input basis and an output basis over $\F_q$. For a fixed
step, these choices give classically equivalent MRD codes in $V$.
Only the isotropic ones give stabilizer checks. Their parameters are
$[[mn,n(m-\ell)]]_q$ with rank distance $\ell+1$.
The inequality $\ell<m$ ensures positive encoded dimension.
Isotropy depends on the two bases. For this family we obtain the
following results.
\begin{enumerate}\setcounter{enumi}{1}
\item \emph{An exact criterion.} For step one, let $T=\Tr_{E/\F_q}$. The output basis gives a
symmetric form $T(xP(y))$ and the input basis gives an alternating
form $T(xH(y))$. If $P_t,H_t$ denote the coefficients of $y^{q^t}$
in the two polynomials, the isotropy test is
$P_tH_{t+j-i}=0$ for all $t$ modulo $n$ and $0\le i,j<\ell$.
In the equivalence criterion \eqref{eq:both} of
Theorem~\ref{thm:paircriterion}, the two forms must transform by
the same Frobenius power and with reciprocal multipliers.
\item \emph{The number of classes.} For (Q2) we first fix an output basis orthonormal for
$T(\gamma xy)$ as in Section~\ref{sec:sq}. We give a lower bound in
\eqref{eq:sqcount} and an asymptotic formula in \eqref{eq:sqasympt}.
When both bases vary, the number of rank-Clifford classes of
isotropic members of the step-one orbit is asymptotic to
\[
 \frac{\epsilon_q}{en}\,q^{n(m-\ell)}
      \prod_{i\ge1}(1-q^{1-2i})
\]
for fixed $q$, $2\le\ell<m$ and $m-\ell\to\infty$, where
$\epsilon_q=1$ for even $q$ and $\epsilon_q=1/2$ for odd $q$
(Theorem~\ref{thm:full}). The proportion of classes represented by
$H(y)=H_m y^{q^m}$ tends to one. For example, at $n=4h$, $m=2h$ and
$\ell=h$, the base-$q$ logarithm of the count increases from
$4h^2-2h-\log_q h+O_q(1)$ to $4h^2-\log_q h+O_q(1)$.
\item \emph{Frobenius steps.} For (Q3), let $a,b$ be units modulo $n$. If $2\le\ell<m$, the
steps give the same classes for $b\equiv\pm a\pmod n$ and disjoint
classes otherwise (Proposition~\ref{prop:step}). The separation
also follows from classical inequivalence of the matrix codes
\citep{lunardon18}. For comparison, at full length and
$2<\ell<n-2$, Neri, Puchinger and Horlemann-Trautmann
\citep[Theorem~5.6(1) of the preprint]{neri20} obtain
$\varphi(n)/2$ classes under semilinear equivalence of
extension-field vector codes, where $\varphi$ is Euler's totient
function. For $\ell=1$ all steps give the same family. For binary
$[[32,16]]_2$ codes of rank distance three, the isotropic members of
the step-one and step-three orbits give $3815$ classes each and
$7630$ classes in all.
\end{enumerate}

\paragraph{Paired twists with rectangular label matrices.}
For $n\mid m$ we use the subfield $H=\F_{q^n}$ of $E=\F_{q^{2m}}$.
Here $H$ denotes a field. Let $q=q_0^u$ with $u\ge3$ odd,
$u\nmid m$ and $1\le\ell<n/2$. Put $K_0=\F_{q_0^{2m}}$, write
$\bar x=x^{q^m}$ and let $\tau$ generate $\Gal(E/K_0)$.
Our checks have the form
\[
 w(a)=\sum_{i=0}^{\ell-1}a_i v_i+
       \eta\sum_{i=0}^{\ell-1}(\tau(a)A)_i v_{\ell+i},
 \qquad a\in E^\ell .
\]
The $v_i$ are successive Moore rows on a basis of $H$. The
automorphism $\tau$ acts nontrivially on $\F_q$. Thus the second
block of coefficients depends additively on the first one. The
mixing matrix $A$ may mix different coefficients.
Multiple twists using linear functionals over the extension field
were considered in \citep{puchinger17}. For $\ell=1$ the polynomial
has the form in \citep[Theorem~7]{otal17} with coefficient
$\eta A_{00}$, evaluated on $H$ without imposing the full-length
norm condition.
\begin{enumerate}\setcounter{enumi}{4}
\item \emph{Optimal codes with nondegenerate span.} Under the hypotheses
of Section~\ref{sec:general} we choose $\eta$ with $\eta\bar\eta=-1$ and a
matrix $A\in\GL_\ell(H)$ satisfying \eqref{mix}. Put
$c=N_{E/K_0}(\eta)$. If $[H(c):H]>\ell$,
Theorem~\ref{construction} gives an optimal code of rank distance
$\ell+1$ and a chain of additive MRD spaces
$C=C_0\subsetneq\cdots\subsetneq C_{n-2\ell}=C^\perp$.
The $\F_q$-span of $C$ has dimension $4m\ell$ and zero radical.
Thus $C$ is not rank-Clifford equivalent to any check space
contained in an $\F_q$-linear isotropic space
(Proposition~\ref{prop:span}). For $\ell\ge2$, the span dimension
also excludes classical equivalence to checks supported on a fixed set
of at most $\ell+1$ Moore rows (Corollary~\ref{separate}). In odd characteristic
Theorem~\ref{boundary} gives a further construction of $C$
under its additional degree and determinant hypotheses.
\item \emph{Equivalence for fixed $\tau$.} For (Q4) we take characteristic two, ordinary Frobenius step $s=1$,
weights $\gamma=\delta=1$ and a fixed generator $\tau$. We require
$[H(c):H]>\ell$ for each code. Within this family classical
equivalence and rank-Clifford equivalence coincide. They hold
precisely when one field automorphism carries $c$ to $c'$ and $A$
to $A'$ (Theorem~\ref{classification}). For $[[50,10]]_8$ codes of
rank distance three in our example, each of the two generators
gives $560\,336$ classes. The sets are disjoint, giving
$1\,120\,672$ classes in all.
\end{enumerate}

\section{Equivalence on the physical error space}\label{sec:ambient}
In this section we fix the notation and we define the two notions of
equivalence. We determine the Clifford operations which preserve the
rank of every Pauli label (Theorem~\ref{thm:group}). We also show that
for fixed $q,n,m,\ell$, neither the rank distribution of $C$ nor that
of $C^\perp$ distinguishes members of the MRD family in
Lemma~\ref{lem:mrd} (Proposition~\ref{prop:distribution}).

Let $q=p^e$ with $p$ prime and put $V=\F_q^{n\times 2m}$,
$J=\left(\begin{smallmatrix}0&I_m\\-I_m&0\end{smallmatrix}\right)$.
Use
\[
 b(A,B)=\mathrm{tr}(AJB^T),\qquad
 [A,B]=\Tr_{q/p} b(A,B).
\]
Here $\mathrm{tr}$ is matrix trace. We use subscripts on field
traces and norms to specify the fields or their cardinalities.
The Pauli label $A=(X\mid Z)$ describes translations by $X$
and phases given by the absolute trace pairing with $Z$.
If $U_A$ and $U_B$ are the corresponding Pauli operators, then
\[
 U_A U_B U_A^{-1} U_B^{-1}=\exp(-2\pi i[A,B]/p)\,I .
\]
This product is the group commutator. It records the phase acquired
when interchanging the two operators.
We include all scalar phases in the Pauli group. Its unitary
normalizer is the Clifford group.
For an additive check space $C\subsetneq C^\perp$, with
orthogonality taken with respect to $[\ ,\ ]$, we have
\[
 K=q^{mn}/|C|,\qquad d_R=\min\{\rk A:A\in C^\perp\setminus C\}
 \quad (K>1).
\]
Indeed, averaging the rephased checks gives a projector of trace
$K$ \citep{ketkar06}. The logical Pauli labels modulo checks form
$C^\perp/C$. For $A\in C^\perp\setminus C$, the operator $U_A$
preserves the code and has trace zero on it, since no term in
the product of the projector with $U_A$ has label zero. Thus
$U_A$ acts nonscalarly on the code. We write $[[mn,k]]_q$ when
$K=q^k$ with $k$ integral.

We now define the two notions of equivalence.

\begin{definition}
Two stabilizer codes on the same layout are \emph{rank-Clifford
equivalent} if a Clifford unitary maps one coding space onto the other
and the induced permutation of all Pauli labels preserves matrix rank.
A \emph{classical equivalence} is a rank-distance isometry of the
entire matrix space taking one check space onto the other. By Hua's
theorem \citep{seguins15}, for $n,2m\ge2$ these are the maps
$A\mapsto L A^\sigma R+D$ with invertible factors and a field
automorphism, also allowing transposition in the square case.
For additive codes we can remove the translation since the image of
zero belongs to the target.
\end{definition}

This definition tests every Pauli label, including sums of labels
outside the stabilizer. An implementation using only a particular
gate set can impose extra restrictions. Every separation proved here
also holds for a subgroup. If arbitrary Clifford operations are allowed
without a constraint on errors, all isotropic spaces of a given
prime-field dimension lie in one orbit. Indeed, any linear isomorphism
between them preserves the form, which vanishes on each space.
By Witt's lemma over $\F_p$ it extends to an isometry of $V$
\citep[Theorem~3.4]{sprehn20}.

A Clifford unitary preserves the rank of every label if and only if
its label map sends every label of rank one to a label of rank one.
Indeed, this map is an additive bijection of $V$, so it permutes the
finite set of the labels of rank one. The rank of a matrix is the
smallest number of matrices of rank one whose sum it is, and hence the
map does not increase the rank. The same argument for the inverse map
gives equality.

Let $\Sp(V)$ be the group of the $\F_p$-linear bijections of $V$ which
preserve $[\ ,\ ]$. The label map of a Clifford unitary is in
$\Sp(V)$, and every element of $\Sp(V)$ is the label map of a Clifford
unitary (see the proof of Theorem~\ref{thm:group}). Hence rank-Clifford
equivalence is the equivalence of the check spaces under the subgroup
of $\Sp(V)$ of the maps which preserve the rank.
Theorem~\ref{thm:group} determines this subgroup.

\begin{theorem}\label{thm:group}
Suppose $n,2m\ge2$. The label actions of the rank-preserving
Clifford operations are precisely the maps
\begin{equation}\label{eq:group}
 A\longmapsto L A^\sigma R,\qquad
 L^TL=\lambda I_n,\qquad RJR^T=\lambda^{-1}J,
\end{equation}
where $\sigma\in\mathrm{Gal}(\F_q/\F_p)$ and $\lambda\in\F_q^*$.
This includes the case $n=2m$. Consequently two stabilizer codes
are rank-Clifford equivalent if and only if one such map takes the
first check space onto the second.
\end{theorem}
\begin{proof}
Conjugation preserves the label addition law and the commutator.
Conversely, every prime-field symplectic label map has a Clifford
lift; see \citep{bolt61a} for odd $p$ and \citep{bolt61b} for $p=2$.
For completeness we give an argument. Take the shift and phase generators of the $emn$
prime-dimensional factors in trace-dual coordinates. Choose Pauli
representatives of their images and adjust phases to make their
$p$th powers identity, also when $p=2$. The generator relations
are preserved. A common unit eigenvector of the new phase generators
with eigenvalue one exists by averaging their group (the average has
trace one). Its translates by the new shift generators form an
orthonormal basis by the commutation relations. The unitary carrying
the usual basis to this basis gives the lift. A discrepancy between
check characters is a character of the additive check space. It is
implemented by a Pauli since every linear functional on that space
extends to $V$ and the form is nondegenerate. Finally a stabilizer
projector has Pauli support exactly its check space, so a map of
coding spaces necessarily maps the checks.

For additive maps the rank-preserver step admits a direct proof.
Through zero the maximal sets with all pairwise differences of
rank at most one are the sets with a fixed column line or a fixed
row line. Indeed two nonzero decomposable tensors whose difference
has rank at most one share a factor line, and a pair with just one
common line forces every other member to use it. Different sets
of the same type meet only at zero, and opposite types meet in a
line. Thus a rank-preserving additive bijection preserves the two
types or exchanges them, the latter only in the square case by
cardinality. After a possible transpose, the images of the coordinate
lines on each factor can be taken to the coordinate lines by basis
changes. They span because the map is onto.

The resulting map acts on entry $ij$ by an additive bijection
$f_{ij}$ of $\F_q$. The all-one matrix goes to a rank-one matrix
with no zero entry. Diagonal rescalings normalize every $f_{ij}(1)$
to one. For any two rows and columns, the rectangles with rows
$(1,x),(1,x)$ and their transposes still have zero determinant
after the map. Hence, first along columns and then along rows,
we see that all $f_{ij}$ agree. Applying
the common function to the rectangle with rows $(1,x),(y,yx)$
gives multiplicativity. This proves the semilinear form.

For decomposable inputs $uv^T,u'v'^T$, the pairing before trace is
$(u^Tu')(v^TJv')$. Varying one input by an arbitrary field scalar
removes the absolute trace by nondegeneracy. Here the common field
automorphism is absorbed by trace invariance. Equality of
these decomposable bilinear tensors gives exactly the reciprocal
multipliers in \eqref{eq:group}. Exchange of factors would identify
a nonalternating dot product with an alternating form, which is
impossible even in characteristic two. The stated maps plainly
preserve rank and the traced form.
\end{proof}

The map in \eqref{eq:group} can also be realized directly on the
memory. For $Y\in\F_q^{n\times m}$ first permute the computational basis by
$|Y\rangle\mapsto|Y^\sigma\rangle$. Trace invariance gives the same
automorphism on phase labels. Next apply $|Y\rangle\mapsto|LY\rangle$.
On labels this sends $(X,Z)$ to $(LX,L^{-T}Z)=(LX,\lambda^{-1}LZ)$.
Put $D_\lambda=\operatorname{diag}(I_m,\lambda^{-1}I_m)$. Since
$D_\lambda JD_\lambda^T=RJR^T$, the matrix $D_\lambda^{-1}R$ is symplectic. Applying the
same Clifford with this matrix on every layer gives
$LA^\sigma R$, as required. The change of check characters, if
needed, is a Pauli operation. The map involving $L$ may mix layers.

The next lemma follows from \citep[Theorem~3.11]{matsumoto26}. We include a
short proof. The entropy argument in it is that of \citep{cerf97} for the
quantum Singleton bound, with each row as a site of dimension $q^m$.
For stabilizer codes with positive integral $k$ see also \citep[Proposition~III.2, (18)]{kim26}.

\begin{lemma}\label{lem:mrd}
Suppose $n\le 2m$, $1\le\ell<n/2$ and $C$ is an isotropic additive
maximum rank distance (MRD) code in $V$ of size $q^{2m\ell}$ and minimum nonzero rank
$n-\ell+1$. The associated stabilizer code has $k=m(n-2\ell)$ and $d_R=\ell+1$,
and is optimal for this distance.
\end{lemma}
\begin{proof}
After any invertible change of row coordinates, projection onto the
first $\ell$ rows is injective on the check code and hence bijective.
A nonzero word of rank at most $\ell$ in the dual could be supported
on these rows by a row operation with the contragredient operation
on checks, contradicting trace nondegeneracy. Puncturing $\ell+1$
rows of the dual cannot be injective by cardinality, so its minimum
rank is $\ell+1$. This is strictly smaller than the check minimum.
For optimality, every error supported on any $\ell$ rows is detectable,
so that erasure of these rows is correctable. Purify the maximally
mixed code state with a reference $D$ and partition the rows as
$A,B,T$ of sizes $\ell,\ell,n-2\ell$. Erasure correction decouples
$D$ from each of $A,B$ by the scalar compression condition.
Thus $S(D)+S(A)=S(BT)\le S(B)+S(T)$ and similarly interchanging
$A,B$. Addition gives $\log_q K\le m(n-2\ell)$ in base $q$.
\end{proof}

The classical results on MRD duality and rank distribution are due to
Delsarte \citep{delsarte78}. For additive MRD codes, the proof of
\citep[Lemma~3.10]{matsumoto26} also gives the count for each
prescribed column space. We record the consequence for $C$ and
$C^\perp$.

\begin{proposition}\label{prop:distribution}
Within the family of Lemma~\ref{lem:mrd}, the number of words of
any given rank in each of $C$ and $C^\perp$ depends only on the
parameters. Even the counts for each specified column space are fixed.
\end{proposition}
\begin{proof}
An additive MRD space $D$ of size $q^{2mu}$ and minimum rank
$n-u+1$ projects bijectively onto any $u$ rows in any row basis.
For a fixed $j$-dimensional column support $W$ the number of
words with column space contained in $W$ is therefore
$q^{2m\max(0,j-n+u)}$. Indeed one prescribes zero on $n-j$
independent rows, or uses the minimum rank when $n-j\ge u$.
Subtract the counts for all proper subspaces of $W$ inductively.
Apply this to $D=C$ and $D=C^\perp$, with $u=\ell,n-\ell$,
respectively. In particular matching words of the same rank
cannot certify an ambient equivalence. An isometry defined only
on the checks would also have to preserve the ranks of differences.
Here we classify ambient maps.
\end{proof}

\section{Gabidulin checks with a fixed output trace form}
\label{sec:sq}

In this section we fix the form on the output, and we vary the input
basis of a Gabidulin code of step one. We give an exact criterion for
rank-Clifford equivalence (Theorem~\ref{thm:sqcriterion}), a lower
bound on the number of classes (Theorem~\ref{thm:sqcount}) and an
asymptotic formula (Theorem~\ref{thm:sqasymp}).

Let $n=2m$, $1\leq\ell<m$, $q=p^e$ and $E=\mathbb F_{q^n}$.
Even with this restriction on the output form the number of
rank-Clifford classes can grow exponentially in the number of qudits.

\subsection{Evaluation bases and alternating forms}

In this subsection we define the check spaces $C_g$ and characterize
the admissible bases $g$ by alternating forms.

Write $T=\Tr_{E/\F_q}$. We choose $\gamma\in E^*$ so that
$T(\gamma xy)$ admits an orthonormal basis $\beta$ over $\F_q$,
and fix such a basis. For odd $q$, choose $\gamma$ to give a square
Gram determinant. This is possible since scaling the trace form
multiplies its determinant by $N_{E/\F_q}(\gamma)$, and the norm
is onto.
For even $q$, take $\gamma=1$. Then $T(x^2)=T(x)^2$ is not identically
zero, so the form is nonalternating and admits an orthonormal basis \citep{seroussi80}.
For $w\in E^n$, let $\Psi_\beta(w)$ have the coordinate vectors of the
$w_j$ as columns. Thus the symplectic product before the absolute trace
is $T(\gamma wJv^T)$ for the two labels $\Psi_\beta(w),\Psi_\beta(v)$.

For an ordered $\mathbb F_q$-basis $g=(g_1,\ldots,g_n)$ of $E$ put
$g^{[i]}=(g_j^{q^i})_{j=1}^n$ and set
\[
 G_\ell(g)=\sum_{i=0}^{\ell-1} E g^{[i]},\qquad
 C_g=\Psi_\beta(G_\ell(g)),\qquad
 \mu_t(g)=gJ(g^{[t]})^T\quad (0\leq t<n).
\]
Call $g$ admissible if $\mu_t(g)=0$ for $0\leq t<\ell$.
Indeed $g^{[i]}J(g^{[j]})^T=\mu_{j-i}(g)^{q^i}$ for $j\geq i$.
Consequently $C_g$ is self-orthogonal for admissible $g$. Conversely,
pair $ag$ with $g^{[t]}$ for $0\le t<\ell$ and vary $a\in E$.
Nondegeneracy of the trace gives $\mu_t(g)=0$. Thus admissibility
is exactly the isotropy condition for this output basis.

A nonzero
$q$-polynomial of $q$-degree at most $\ell-1$ has kernel of dimension
at most $\ell-1$ on $E$. Evaluation on a basis gives an MRD space of
dimension $n\ell$ over $\F_q$ and minimum rank $n-\ell+1$ \citep{delsarte78,gabidulin85}. By Lemma~\ref{lem:mrd},
the resulting quantum parameters are
\begin{equation}\label{eq:sqparam}
 [[mn,n(m-\ell)]]_q,\qquad d_R=\ell+1 .
\end{equation}
Any two evaluation bases are related by right multiplication by an
element of $\operatorname{GL}_n(q)$. This proves classical equivalence
of all these check spaces.

Let $\mathcal V_\ell$ be the space of polynomials
\begin{equation}\label{eq:sqV}
 H(y)=H_my^{q^m}+
 \sum_{t=\ell}^{m-1}
 \left(H_t y^{q^t}-H_t^{q^{n-t}}y^{q^{n-t}}\right),
 \qquad H_t\in E,\quad H_m^{q^m}=-H_m .
\end{equation}
In the language of alternating codes this is the polynomial space for
the classical alternating $2\ell$-code of
\citep[Section~5.2, (28) and Proposition~5.3]{santonastaso26}. We use its nonsingular
members to parametrize evaluation bases.
Here and below $H_i$ for $0\leq i<n$ denotes the coefficient of
$y^{q^i}$, including the coefficients determined by the displayed ones.
Each $B_H(x,y)=T(xH(y))$ is alternating, also in characteristic two.
The paired terms cancel on the diagonal by invariance of the trace.
For the middle term, $H_m x^{1+q^m}$ has relative trace zero to
$\mathbb F_{q^m}$. The radical is $\ker H$. Uniqueness of the reduced
$q$-polynomial and the dimension of the relative trace kernel give
\begin{equation}\label{eq:sqD}
 D:=\dim_{\F_q}\mathcal V_\ell=n(m-\ell)+m .
\end{equation}

For a nonsingular form the existence of $g$ in the next lemma is
\citep[Lemma~5.3]{matsumoto26}, and the expansion $\Psi_\beta$ is that of
\citep[Section~4]{matsumoto26}.

\begin{lemma}\label{lem:sqforms}
The coefficient lists $(\mu_i(g))_{0\leq i<n}$ for admissible bases
are exactly the coefficient lists of the nonsingular members of
$\mathcal V_\ell$.
\end{lemma}
\begin{proof}
The map $b_g(x)=(T(xg_1),\ldots,T(xg_n))$ is an isomorphism of
$\mathbb F_q$-spaces. Expanding the traces in its second argument gives
\[
 b_g(x)J b_g(y)^T
   =T\left(x\sum_{i=0}^{n-1}\mu_i(g)y^{q^i}\right).
\]
We have $\mu_0(g)=0$ and
$\mu_{n-t}(g)=-\mu_t(g)^{q^{n-t}}$ for $1\leq t<n$.
This proves one inclusion. Conversely a nonsingular alternating form
has a symplectic basis, so $B_H(x,y)=b(x)Jb(y)^T$ for an
$\mathbb F_q$-linear isomorphism $b:E\to\mathbb F_q^n$.
By trace duality $b=b_g$ for a basis $g$. Uniqueness of the coefficients
gives the assertion.
\end{proof}

For instance, take $H(y)=H_m y^{q^m}$ with $H_m\ne 0$ and
$H_m^{q^m}=-H_m$. This gives a nonsingular member of $\mathcal V_\ell$
for every $1\leq\ell<m$.

\subsection{Equivalence of the checks $C_g$}

The full-length Gabidulin automorphism calculation is classical
\citep{nebe16,sheekey16}. We include the argument to make explicit which
similitudes remain available after imposing the commutator form.
For a related recovery of the evaluation line using intersections
of Frobenius conjugates, see
\citep[Propositions~4.1 and~4.3]{chenhuma26}.

The next theorem is the main result of this subsection.

\begin{theorem}\label{thm:sqcriterion}
For admissible $g,g'$ the codes with checks $C_g,C_{g'}$ are
rank-Clifford equivalent if and only if there exist
$\alpha\in E^*$, $\lambda\in\mathbb F_q^*$ and $0\leq j<en$ such that
\begin{equation}\label{eq:sqorbit}
 \mu_t(g')=\lambda^{-1}\alpha^{1+q^t}\mu_t(g)^{p^j}
 \qquad(0\leq t<n).
\end{equation}
\end{theorem}
\begin{proof}
By Theorem~\ref{thm:group} an equivalence acts by $A\mapsto L A^\sigma R$
where $L^TL=\lambda I$ and $RJR^T=\lambda^{-1}J$.
In field coordinates the action on columns before applying $R$ is a
$\sigma$-semilinear bijection $F:E\to E$.

The $\F_q$-linear maps $P:E\to E$ satisfying
$P(G_\ell(g))\subseteq G_\ell(g)$ under entrywise action are
precisely the multiplications by elements of $E$.
In fact, write $P(x)=\sum_{i=0}^{n-1}b_i x^{q^i}$.
Since $g$ is a basis, the vectors $g^{[i]}$, $0\leq i<n$, are
$E$-linearly independent by the polynomial root bound.
The condition $P(g)\in G_\ell(g)$ gives $b_i=0$ for $i\geq\ell$.
Using $P(g^{[\ell-1]})\in G_\ell(g)$ then gives $b_i=0$ for
$1\leq i<\ell$, since $2\ell-2<n$.
Right multiplication by $R$ commutes with every such entrywise
$\mathbb F_q$-linear map. Hence $F$ conjugates the multiplication field
onto itself. The induced field automorphism is $a\mapsto a^{p^j}$
for some $j$, and evaluation at $1$ gives $F(x)=d x^{p^j}$ with $d\ne0$.
It follows that $G_\ell(g')=G_\ell(g^{p^j}R)$, where $p^j$ acts entrywise.
Writing $g'$ in the first $\ell$ Frobenius rows of $g^{p^j}R$ and
applying the shift $\ell-1$ as above gives $g'=\alpha g^{p^j}R$.
This proves \eqref{eq:sqorbit}.

Conversely put $w=\alpha g^{p^j}$ and write $g'=wR$ with
$R\in\operatorname{GL}_n(q)$. Equation~\eqref{eq:sqorbit} and the
trace identity in Lemma~\ref{lem:sqforms} yield
$RJR^T=\lambda^{-1}J$ since $b_w$ is onto.
Choose $d\in E^*$ with
\[
 d^2=\lambda\gamma^{p^j-1}.
\]
Such a $d$ exists by bijectivity of squaring in characteristic two.
In odd characteristic the exponent $p^j-1$ is even and every element of
$\mathbb F_q^*$ is a square in $E$ since $n$ is even. We have
\[
 T(\gamma d^2 x^{p^j}y^{p^j})
     =\lambda T(\gamma xy)^{p^j}.
\]
Therefore $x\mapsto d x^{p^j}$ on columns has coordinate form
$v\mapsto L v^\sigma$, where $\sigma(a)=a^{p^j}$ on $\mathbb F_q$
and $L^TL=\lambda I$.
Together with $R$ it maps $C_g$ onto $C_{g'}$, as the factors
$d$ and $\alpha$ do not affect the $E$-linear spans.
Theorem~\ref{thm:group} proves sufficiency.
\end{proof}

\subsection{A finite lower bound on the number of classes}

We give an elementary count using the first moment of the size
of the radical. Lemma~\ref{lem:sqmoments} below gives higher moments.

\begin{theorem}\label{thm:sqcount}
For the parameters \eqref{eq:sqparam} there are at least
\begin{equation}\label{eq:sqcount}
 \left\lceil
 \left(1-\frac{(q^n-1)q^{1-n}}{q^2-1}\right)
 \frac{q^{n(m-\ell)+m}}{en(q^n-1)}
 \right\rceil
\end{equation}
rank-Clifford classes in a single classical rank-metric equivalence
class of MRD check spaces.
\end{theorem}
\begin{proof}
Fix $y\ne0$ in $E$. We claim that the image of
$\mathcal V_\ell\to E$, $H\mapsto H(y)$, is the hyperplane
$\{z:T(yz)=0\}$. Alternation gives containment. If
$T(xH(y))=0$ for every $H$, the middle term of \eqref{eq:sqV}
implies $xy^{q^m}\in\mathbb F_{q^m}$. Indeed, the annihilator under
$T$ of the relative trace kernel is $\mathbb F_{q^m}$ by transitivity
and dimension. Dividing by $y^{1+q^m}$ gives $x/y\in\mathbb F_{q^m}$.
Using the free coefficient at $t=m-1$ now gives
\[
 T\bigl(H_t(xy^{q^t}-x^{q^t}y)\bigr)=0\qquad\text{for all }H_t\in E .
\]
Thus $x/y$ is fixed by both $q^m$- and $q^{m-1}$-Frobenius, so
$x/y\in\mathbb F_q$. The annihilator has dimension one as claimed.

For uniform $H\in\mathcal V_\ell$ this gives
$\Pr[H(y)=0]=q^{1-n}$. Summing over $y\ne0$ shows that the expected
number of nonzero radical elements is $(q^n-1)q^{1-n}$.
Since an alternating form has even rank and $n$ is even, each singular
form contributes at least $q^2-1$ such elements. The nonsingular
fraction is therefore at least the factor in parentheses
in \eqref{eq:sqcount}. This factor exceeds $1/3$ for every $q$.

For each $j$, replacing $(\alpha,\lambda)$ in \eqref{eq:sqorbit} by
$(b\alpha,b^2\lambda)$ with $b\in\mathbb F_q^*$ leaves the entire list
unchanged. Thus a single class accounts for at most $en(q^n-1)$
coefficient lists. Apply Lemma~\ref{lem:sqforms} and
Theorem~\ref{thm:sqcriterion}.
\end{proof}

The count in \eqref{eq:sqcount} uses the trace-orthonormal output
basis fixed above. The restriction matters. In Section~\ref{sec:finite}
we shall see how different output forms change the allowable input
forms.

\subsection{Explicit representatives on two exponents}

The count above does not require the computation of orbit representatives.
The following subfamily has a simple test for choosing them.
Take $\ell\leq t<m$, put $r=\gcd(t,n)$ and suppose $n/r$ is even.
Then $t/r$ is odd, and $\gcd(2t,n)=2r$. Define
\[
 H(y)=a y^{q^t}-a^{q^{n-t}}y^{q^{n-t}},\quad
 z_a=N_{E/\mathbb F_{q^{2r}}}(a),\quad
 u_a=z_a^{q^r-1}\qquad(a\in E^*).
\]
The form is nonsingular exactly when $u_a\ne1$. A rank test of this kind
for forms on two exponents is in \citep[Lemma~2]{gow09}. Indeed, raising
$H(y)=0$ to the $q^t$-th power gives
$y^{q^{2t}-1}=a^{1-q^t}$ for $y\ne0$. In the cyclic group $E^*$ the
image of this power map is the kernel of the norm to
$\mathbb F_{q^{2r}}$, by containment and equality of orders. Solvability
is therefore equivalent to $z_a^{q^t}=z_a$, or $u_a=1$.

For fixed $t$ and nonsingular forms, the associated stabilizer codes
are rank-Clifford equivalent if and only if $u_{a'}=u_a^{p^j}$ for
some $j$. Necessity follows from
\eqref{eq:sqorbit}, since norms of elements of $\mathbb F_q^*$ and
of $(1+q^t)$-th powers lie in $\mathbb F_{q^r}^*$.
Conversely the homomorphism $a\mapsto u_a$ is onto the group of order
$q^r+1$ in $\mathbb F_{q^{2r}}^*$ by norm surjectivity. Its kernel
consists precisely of the $(1+q^t)$-th powers. Indeed these powers
belong to the kernel, and the solutions of $\alpha^{q^t}=\alpha^{-1}$
lie in $\mathbb F_{q^{2r}}^*$ and are exactly the $q^r+1$ elements
of norm one to $\mathbb F_{q^r}$. Equality of indices proves the claim.
Thus $a'/a^{p^j}=\alpha^{1+q^t}$ for some $\alpha$. The paired
coefficient in \eqref{eq:sqV} then also satisfies \eqref{eq:sqorbit}
with $\lambda=1$. This proves sufficiency.

We illustrate this test with an example.

\begin{example}
For $q=3$, $n=8$, $m=4$, $\ell=2$, the common parameters are
$[[32,16]]_3$ with $d_R=3$. At $t=2$ the nonidentity elements of a
cyclic group of order $10$ split under cubing into three orbits,
represented by exponents $1,2,5$ of a generator. At $t=3$ the analogous
group has order $4$, with representatives $1,2$. The middle term alone
adds a sixth class since distinct coefficient supports are invariant.
Take a primitive element $w$ of $E$. For the first five classes take
$a$ to be the indicated powers of $w$. For the sixth take $H_4=w^{41}$,
since $(w^{41})^{80}=w^{3280}=-1$. In each case obtain $g$ by
Lemma~\ref{lem:sqforms}. These six representatives use only one or two
exponents. Including larger supports, \eqref{eq:sqcount} gives at least
$41\,529$ classes for these same parameters.
\end{example}

\subsection{Nonsingular forms and the asymptotic class count}\label{sec:sqsharp}

We now count nonsingular coefficient lists exactly and estimate the
contribution of their stabilizers. The distribution of ranks in
alternating codes is a classical subject, going back to Delsarte and
Goethals \citep{delsarte75}. We give a direct argument for \eqref{eq:sqV}
so that the relation between this distribution and the orbit count
is explicit. Put $s=m-\ell$, so $D=ns+m$, and define
\[
 \mathcal P_s(X)=\prod_{i=1}^s\frac{X-q^{2i}}{1-q^{2i}},
 \qquad a_b=\prod_{i=1}^{b}(1-q^{1-2i}),\quad a_0=1.
\]
Write $\genfrac{[}{]}{0pt}{}{n}{j}_q$ for a Gaussian coefficient.
The probability that a uniformly chosen alternating form on an
$n$-dimensional space has radical of dimension $2r$ is
\begin{equation}\label{eq:altdistribution}
 \pi_r=\genfrac{[}{]}{0pt}{}{n}{2r}_q\,
 q^{\binom{n-2r}{2}-\binom n2}a_{m-r}
 \qquad(0\le r\le m).
\end{equation}
Indeed, choose the radical and a nonsingular alternating form on
the quotient. In dimension $2b$, counting ordered bases modulo
symplectic bases gives $|\GL_{2b}(q)|/|\mathrm{Sp}_{2b}(q)|
=q^{\binom{2b}{2}}a_b$ such forms.
Indeed there are $q^{2b}-1$ choices for the first vector of a
symplectic basis and $q^{2b-1}$ choices for a partner pairing to one.
Continue in their common perpendicular, of dimension $2b-2$.
This gives the order of the symplectic group used in the quotient.

We first need the following lemma on the dimension of the kernel.

\begin{lemma}\label{lem:sqmoments}
If $H$ is uniform in $\mathcal V_\ell$ and $z=\dim_{\F_q}\ker H$, then
\[
 \mathbb E\left[\genfrac{[}{]}{0pt}{}{z}{j}_q\right]
 =\genfrac{[}{]}{0pt}{}{n}{j}_q\,q^{-nj+\binom{j+1}{2}}
 \qquad(0\le j\le s).
\]
The same identities hold for the radical dimension of a uniform
alternating form.
\end{lemma}
\begin{proof}
Fix independent $y_1,\ldots,y_j$ in $E$ over $\F_q$.
We compute the rank of $H\mapsto (H(y_a))_{a=1}^j$.
A tuple $(x_a)_{a=1}^j$ in the annihilator for the trace pairing
satisfies $\sum_a T(x_aH(y_a))=0$ for every $H$. Consider
\[
 Q(w)=\sum_{a=1}^j\bigl(x_a T(y_aw)-y_aT(x_aw)\bigr).
\]
Varying $H_t$ in \eqref{eq:sqV} shows that the coefficient
$\sum_a(x_ay_a^{q^t}-y_ax_a^{q^t})$ vanishes for
$\ell\le t<m$, hence also for $m<t\le n-\ell$ by conjugation.
At $t=m$, varying $H_m$ implies that $\sum_a x_a y_a^{q^m}$
lies in $\F_{q^m}$, the annihilator of the relative trace kernel.
This gives the same vanishing in the middle, including when $q$ is even.

The remaining exponents of $Q$ lie in the cyclic interval
$1-\ell,\ldots,\ell-1$. Raising the output to the $q^{\ell-1}$-th
power and reducing modulo $w^{q^n}-w$ bounds the nullity of any nonzero
such map by $2\ell-2$. This would give rank at least $2s+2$, whereas
the image lies in the span of the $2j$ elements $x_a,y_a$.
Thus $Q=0$. Since $w\mapsto(T(y_a w))_a$ is onto, reduction modulo the
span of the $y_a$ shows that each $x_a$ belongs to that span.
Writing $x_a=\sum_b d_{ba}y_b$ now gives $d_{ba}=d_{ab}$.
Conversely every symmetric array gives an annihilator tuple by
alternation. The evaluation rank is therefore $nj-\binom{j+1}{2}$.

The probability that the chosen $j$-space lies in the radical is
$q^{-nj+\binom{j+1}{2}}$. For all alternating forms the same probability
follows by counting forms on the quotient by that space. Summing over
the $j$-spaces proves both assertions.
\end{proof}

Now we state the main result of this subsection.

\begin{theorem}\label{thm:sqasymp}
Let $N$ count the nonsingular members of $\mathcal V_\ell$ and let
$B^{\rm fix}_{q,n,\ell}$ count the rank-Clifford classes represented by the $C_g$ for
admissible $g$. Then
\begin{align}
 N &=q^D\sum_{r=0}^m\pi_r \mathcal P_s(q^{2r})-\mathcal P_s(q^n),
 \label{eq:exactnon}\\
 0&\le B^{\rm fix}_{q,n,\ell}-\frac{N}{en(q^n-1)}
 \le q^{n\lceil s/2\rceil+m}.\label{eq:burnbound}
\end{align}
For fixed $q$ and $s=m-\ell\to\infty$,
\begin{equation}\label{eq:sqasympt}
 B^{\rm fix}_{q,n,\ell}\sim\left(\prod_{i=1}^\infty(1-q^{1-2i})\right)
       \frac{q^{ns+m}}{en(q^n-1)} .
\end{equation}
\end{theorem}
\begin{proof}
As a polynomial in $q^z$, the coefficient
$\genfrac{[}{]}{0pt}{}{z}{j}_q$ has degree $j$ with nonzero leading
coefficient. Thus Lemma~\ref{lem:sqmoments} gives equality of expectations
for every polynomial in $q^z$ of degree at most $s$.
A nonzero $H$ has nullity at most $2s$, since its exponents are in
$[\ell,n-\ell]$ and raising the output to the inverse
$q^\ell$-Frobenius rotates this interval to $[0,2s]$.
The nullity is even. Hence $\mathcal P_s(q^z)$ indicates nonsingularity for
every nonzero $H$. Subtracting the contribution of $H=0$ proves
\eqref{eq:exactnon}.

For fixed $q$, the product formula for the Gaussian coefficient gives
$\pi_r=O_q(q^{-2r^2+r})$. For $r>s$ the definition gives
$|\mathcal P_s(q^{2r})|=O_q(q^{2rs-s(s+1)})$, since
$\prod_{i\ge1}(1-q^{-2i})>0$. In their product the exponent at
$r=s+1$ is $-(s+1)^2$ and decreases by at least one at each subsequent
step. Also $q^{-D}|\mathcal P_s(q^n)|=O_q(q^{-m-s(s+1)})$.
Since $m\ge s+1$, we obtain
\[
 N/q^D=a_m+O_q\bigl(q^{-(s+1)^2}\bigr).
\]

For the orbit calculation, take the semidirect product of
$E^*\times\F_q^*$ by $\mathrm{Gal}(E/\F_p)$ acting on both factors,
and quotient by $\{(b,b^2):b\in\F_q^*\}$ in the first two factors.
This group has order $en(q^n-1)$ and acts by \eqref{eq:sqorbit}.
Indeed the action on forms is induced by scaling both arguments,
scaling the value and applying field automorphisms. Its orbits on
nonsingular lists are the desired classes by Theorem~\ref{thm:sqcriterion}.

If $0<j<en$, a fixed coefficient satisfies $x=u x^{p^j}$ for some
$u\ne0$. There are at most $p^{\gcd(j,en)}\le q^{n/2}$ solutions,
by taking ratios of nonzero solutions. For $j=0$, a nonidentity
element with $\alpha\in\F_q^*$ fixes only zero. Otherwise a nonzero
fixed coefficient requires $\alpha^{q^t}=\lambda/\alpha$.
Such indices belong to one residue class modulo
$[\F_q(\alpha):\F_q]\ge2$. At most $\lceil s/2\rceil$ of the $s$
free coefficients can then be nonzero. In either case allowing all
$q^m$ choices for the middle term bounds the number of fixed lists by
$q^{n\lceil s/2\rceil+m}$. The orbit-counting lemma gives
\eqref{eq:burnbound}. The relative contribution of the nonidentity
elements is $O_q(en\,q^{-n(\lfloor s/2\rfloor-1)})$ as $s\to\infty$,
which proves \eqref{eq:sqasympt}.
\end{proof}

In particular for $n=4h$, $m=2h$ and $\ell=h$, the number of classes
is asymptotic to
$\bigl(\prod_{i\ge1}(1-q^{1-2i})\bigr)q^{4h^2-2h}/(4eh)$.
For small layouts the stabilizers have a visible effect. The following
finite computation illustrates the difference between the mass
$N/(en(q^n-1))$ and the number of classes.
\begin{center}
\begin{tabular}{crrr}
\hline
$q$ & $N$ & $\lceil N/(en(q^n-1))\rceil$ & $B^{\rm fix}_{q,n,\ell}$ \\
\hline
$2$ & $442\,304$ & $217$ & $238$ \\
$3$ & $2\,228\,331\,384$ & $42\,461$ & $43\,037$ \\
\hline
\end{tabular}\\[3pt]
{\small $n=8$, $m=4$, $\ell=2$, with parameters
$[[32,16]]_q$ and $d_R=3$.}
\end{center}

Here is the enumeration procedure for the last column. In the binary
and ternary cases take a primitive element $w$ satisfying
$w^8=1+w^2+w^3+w^4$ and $w^8=1+w^3$, respectively.
Record each nonzero coefficient by its exponent modulo $M=q^8-1$,
with a separate symbol for zero. If $t$ is the first nonzero position
among $2,3$, restrict its exponent to the interval from $0$ to
$\gcd(M,1+q^t)-1$. The action of $\alpha$ alone meets this slice
for every orbit. For each unmarked list in the slice and each
$j,\lambda$, solve the congruence in \eqref{eq:sqorbit} returning
the leading exponent to the slice. Mark the images from all
$\gcd(M,1+q^t)$ solutions for the exponent of $\alpha$. Count one
class if the images of $1,w,\ldots,w^7$ under $H$ are independent.
The nonzero middle terms alone form one more class by norm surjectivity.
As a check, the size of each orbit's intersection with the slice,
multiplied by $M/\gcd(M,1+q^t)$, gives the full orbit size, since
the translates of the slice by distinct leading exponent shifts are
disjoint. The sum over
nonsingular orbits agrees with \eqref{eq:exactnon} in both cases.

\subsection{A linear system for inequivalence}
The following inexpensive test is motivated by the Lyapunov
invariant for Hermitian congruence in \citep{santonastaso26zhou}. There the same change of basis acts by
congruence. Here there are two factors with different adjoints.
For a linear check space define
\[
 \mathcal T(C)=\{(U_L,U_R):U_L^T+U_L=0,\ U_RJ+JU_R^T=0,\
            U_LA+AU_R\in C\text{ for all } A\in C\}.
\]
All matrices in this system are over $\F_q$. Its dimension is
a rank-Clifford invariant, since \eqref{eq:group} transports the pair
to $(LU_L^\sigma L^{-1},R^{-1}U_R^\sigma R)$.
The system is useful even when no evaluation basis has been supplied.

The next proposition gives this dimension for the check spaces $C_g$.

\begin{proposition}\label{prop:linear}
For $C_g$ let $I=\{t:\mu_t(g)\ne0\}$ and
$r=\gcd(n,\{t:t\in I\})$. In even characteristic
$\dim_{\F_q}\mathcal T(C_g)=n+r$. In odd characteristic the dimension
is $r$ if $n/r$ is even and every $t/r$, $t\in I$, is odd, and zero
otherwise.
\end{proposition}
\begin{proof}
Identify a check with a map
$f(x)=\sum_{i=0}^{\ell-1} a_i x^{q^i}$ on $E$, in the input basis
$g$ and output basis $\beta$. Write $P,Q$ for the linearized
polynomials representing $U_L,U_R$ on output and input. Preservation
means $P\circ f+f\circ Q$ has support in $[0,\ell-1]$ modulo $n$.
For every shift $j\ne0$ modulo $n$ there is $0\le i<\ell$ with
$i+j$ outside this interval. Test $f(x)=a x^{q^i}$. On $i+j$ the
coefficient is $P_j a^{q^j}+a Q_j^{q^i}$, forcing both coefficients
to vanish since $a$ varies over $E$. Thus $P,Q$ are multiplications
by $b,d\in E$ respectively. The weighted trace dot product gives
$2b=0$. For the other condition,
$b_g(x)U_R=b_g(dx)$, so $B_H(dx,y)+B_H(x,dy)=0$ is equivalent to
$d+d^{q^t}=0$ for every $t\in I$.
In characteristic two these are the fixed-field equations for
$\F_{q^r}$. In odd characteristic a nonzero solution requires the
subgroup generated by the indicated Frobenius powers to admit a
sign character negative on each generator in the list. In a cyclic
group this says exactly that $n/r$ is even and all $t/r$ are odd.
Then the solutions form the trace-zero line of
$\F_{q^{2r}}/\F_{q^r}$, as follows by applying the generator
$x\mapsto x^{q^r}$. This proves the formula.
\end{proof}
In the ternary example the two-exponent choices $t=2,3$ and the
middle term alone give dimensions $2,1,4$ respectively. This
test separates those supports, while the norm test is still needed
to separate the three orbits with $t=2$.

\section{The full step-one orbit and changes of step}\label{sec:all}

In this section we allow both bases to vary. We give the criterion for
rank-Clifford equivalence in the classical orbit of the Gabidulin code
of step one (Theorem~\ref{thm:paircriterion}), we determine the number
of classes asymptotically (Theorem~\ref{thm:full}), and we compare the
Frobenius steps (Proposition~\ref{prop:step}).

Keep $n=2m$, $1\le\ell<m$ and
$s=m-\ell$. A step of one means that successive monomials in the
Gabidulin polynomial have exponents $1,q,\ldots,q^{\ell-1}$.
We consider other steps in Section~\ref{sec:step}. All coefficient
indices in this section are taken modulo $n$.

For an isomorphism $\pi:E\to\F_q^n$ over $\F_q$ and an input basis
$g$, write $C_{\pi,g}$ for the matrices with columns $\pi(f(g_i))$,
where $f(x)=\sum_{j=0}^{\ell-1}a_jx^{q^j}$.
Define the reduced polynomials $P,H$ by
\[
 \pi(x)^T\pi(y)=T(xP(y)),\qquad
 b_g(x)Jb_g(y)^T=T(xH(y)).
\]
Write $P_t,H_t$ for their coefficients at $y^{q^t}$.
Thus $P$ represents a symmetric form congruent to the dot product,
and $H$ represents an arbitrary nonsingular alternating form.
In particular $P_{-t}=P_t^{q^{n-t}}$ and
$H_{-t}=-H_t^{q^{n-t}}$, with $H_0=0$.
Every such pair occurs, by the definitions and trace duality.

The next theorem is the criterion for the step-one orbit.

\begin{theorem}\label{thm:paircriterion}
Every check space in the classical equivalence class of the
full-length Gabidulin code of step one and dimension $\ell$ over $E$
can be written as $C_{\pi,g}$ for some $\pi,g$. This space is
isotropic precisely when
\begin{equation}\label{eq:support}
 P_t H_{t+j-i}=0\qquad(t\bmod n,\ 0\le i,j<\ell).
\end{equation}
Two isotropic spaces $C_{\pi,g}$ and $C_{\pi',g'}$ are
rank-Clifford equivalent if and only if
there are $d,\alpha\in E^*$, $\lambda\in\F_q^*$ and $0\le v<en$
such that for every $t$
\begin{equation}\label{eq:both}
 d^{1+q^t}P'_t=\lambda P_t^{p^v},\qquad
 H'_t=\lambda^{-1}\alpha^{1+q^t}H_t^{p^v}.
\end{equation}
\end{theorem}
\begin{proof}
Left and right basis changes give arbitrary output and input bases.
An entrywise field automorphism is absorbed by applying a common
Frobenius lift to the two field bases and to the coefficients.
Transposition gives the trace adjoint in the exchanged trace-dual
bases. Indeed the transpose takes the coordinate matrix of $f$
to that of $f^*$ because $T(x f(y))=T(f^*(x)y)$.
Its exponents are $1-\ell,\ldots,0$ modulo $n$, with arbitrary
coefficients. Shifting the new input basis by the $q^{1-\ell}$
Frobenius power (read cyclically) gives the original interval of
exponents. This proves the first assertion, including the transpose case.

Before taking the absolute trace, the pairing for monomials with
coefficients $a,b$ and indices $i,j$ is
\[
 T\left(a\sum_t P_t b^{q^t}H_{t+j-i}^{q^i}\right).
\]
Varying $a$ removes both traces by nondegeneracy. Varying $b$ then
gives \eqref{eq:support} by uniqueness of the reduced polynomial.

In the proof of Theorem~\ref{thm:sqcriterion}, the determination of
the multiplication field uses only the interval of exponents.
It therefore applies unchanged to the two output coordinate maps.
In particular $L\pi(x)^\sigma=\pi'(d x^{p^v})$ and
$g'=\alpha g^{p^v}R$ for the factors of \eqref{eq:group}.
The condition on $L$ is equivalent to
\[
 T\bigl(d x^{p^v} P'(d y^{p^v})\bigr)
      =\lambda T(xP(y))^{p^v}.
\]
Comparing coefficients gives the first equation of \eqref{eq:both}.
The input form gives the second, as before.
Conversely define $L$ and $R$ by the displayed coordinate relations,
using $\sigma$ induced by $p^v$. The same identities verify both
similitude conditions. They carry the two evaluation spaces onto
each other, since all coefficients are free.
\end{proof}

\subsection{Counting admissible symmetric forms}

For $\ell\ge2$ the leading term in the count comes from
$H(y)=H_m y^{q^m}$, that is, $H_m\ne0$ and $H_t=0$ for $t\ne m$.
By \eqref{eq:support} the allowed output polynomials then lie in
\[
 \mathcal W_s=\left\{P(y)=P_0y+
  \sum_{t=1}^s(P_t y^{q^t}+P_t^{q^{n-t}}y^{q^{n-t}}):
            P_0,\ldots,P_s\in E\right\}.
\]
The forms $T(xP(y))$ with $P\in\mathcal W_s$ are symmetric, and they
form the additive code in \citep[Theorem~5.3]{schmidt20} with ambient
dimension $n$ and $d=n-2s=2\ell$.
Put $a_\infty=\prod_{i\ge1}(1-q^{1-2i})$ and set
$\epsilon_q=1$ for even $q$ and $\epsilon_q=1/2$ for odd $q$.
We take the Gaussian coefficient to be zero when its lower index
exceeds its upper index.

The next lemma gives the proportion of the output forms which we need.

\begin{lemma}\label{lem:density}
For fixed $q$ and $s\to\infty$, the proportion of $P\in\mathcal W_s$
whose form is congruent to the dot product tends to
$\epsilon_q a_\infty$.
\end{lemma}
\begin{proof}
Give $\mathcal W_s$ the uniform distribution and put $z=\dim_{\F_q}\ker P$.
First, for $0\le j\le s$,
\begin{equation}\label{eq:symmom}
 M_j:=\mathbb E \genfrac{[}{]}{0pt}{}{z}{j}_q=\genfrac{[}{]}{0pt}{}{n}{j}_q q^{-nj+\binom j2}.
\end{equation}
To prove this, take independent $y_1,\ldots,y_j$ and a tuple $(x_a)$
annihilating $(P(y_a))$ for the trace pairing.
The free coefficient $P_0$ gives $\sum_a x_a y_a=0$. Varying the
other free coefficients shows that
\[
 Q(w)=\sum_a\bigl(x_aT(y_aw)+y_aT(x_aw)\bigr)
\]
has zero coefficients from $-s$ to $s$, including the central one.
A nonzero map with the remaining interval of exponents has rank at
least $2s+2$, whereas $Q$ has rank at most $2j$.
As in Lemma~\ref{lem:sqmoments}, $Q=0$ implies
$x_a=\sum_b d_{ba}y_b$, now with $d_{ba}=-d_{ab}$.
In characteristic two the diagonal entries vanish too, since
$\sum_a d_{aa}y_a^2=0$ and the $y_a^2$ are independent over $\F_q$.
Every such alternating array works. This proves \eqref{eq:symmom}
by the evaluation rank $nj-\binom j2$. In any fixed basis, the
first $j$ columns of the Gram matrix of $T(xP(y))$ are therefore
uniform subject to symmetry. Indeed the trace pairing identifies
the $j$ evaluations with these columns, and the symmetry constraints
leave exactly $nj-\binom j2$ free entries.

For $0\le k<s$ set
\[
 F_k(z)=\sum_{j=0}^k(-1)^j q^{\binom j2}\genfrac{[}{]}{0pt}{}{z}{j}_q.
\]
The Gaussian recurrence gives $F_k(0)=1$ and, for $z\ge1$,
$F_k(z)=(-1)^kq^{\binom{k+1}2}\genfrac{[}{]}{0pt}{}{z-1}{k}_q$.
In particular it vanishes for $1\le z\le k$.
For $z\ge k+1$, the ratio
$\genfrac{[}{]}{0pt}{}{z-1}{k}_q/\genfrac{[}{]}{0pt}{}{z}{k+1}_q=(q^{k+1}-1)/(q^z-1)$ is at most
$q^{k+1-z}$. The product formula gives
$M_j\le C_q q^{-j(j+1)/2}$ with
$C_q=\prod_{i\ge1}(1-q^{-i})^{-1}$. Consequently
\begin{equation}\label{eq:error}
 \mathbb E\left(q^{z/2}|F_k(z)-\mathbf1_{z=0}|\right)
 \le q^{\binom{k+1}2+(k+1)/2} M_{k+1}
 \le C_q q^{-(k+1)/2}.
\end{equation}
Let $s\to\infty$ for fixed $k$ and then $k\to\infty$. By
\eqref{eq:symmom}, the nonsingularity probability tends to
\[
 \sum_{j\ge0}\frac{(-q^{-1})^j}{\prod_{i=1}^j(1-q^{-i})}
   =\prod_{i\ge1}(1+q^{-i})^{-1}=a_\infty .
\]
For the first equality, the series $f(x)$ with $x^j$ in the numerator
satisfies $(1-x)f(x)=f(x/q)$ by subtraction. Iterate at $x=-q^{-1}$.
For the second, cancel the even factors. In even characteristic a
nonsingular symmetric form is congruent to the dot product if it is
nonalternating. Alternation here requires $P_0=0$ by trace duality
and bijectivity of squaring, an event of probability $q^{-n}$.

For odd $q$ fix a nontrivial additive character $\psi$ of $\F_q$.
Let $g_\psi=\sum_{a\in\F_q}\psi(a^2)$ and put
$W=g_\psi^{-n}\sum_{x\in E}\psi(T(xP(x)))$.
The identity $|g_\psi|^2=q$ follows by changing variables to
$a-b,a+b$ in the double sum. For $c\ne0$, replacing $a^2$ by $ca^2$
multiplies the sum by the quadratic character of $c$, by counting
square roots. Diagonalization gives $|W|=q^{z/2}$ and, when $z=0$,
$W$ is the quadratic character of the Gram determinant.
Condition on a fixed $j$-space being contained in the radical,
where $j<s$. For any $x$ outside this space, extend a basis of the
space first by $x$ and then to a basis of $E$. The first $j$ Gram
columns are zero. By the calculation for $j+1$ columns, the next
diagonal entry $T(xP(x))$ is still uniform. Only the $q^j$ vectors
in the given space contribute to the conditional expectation of
$W$, which is therefore $q^j g_\psi^{-n}$. Summing over $j$-spaces gives
$\mathbb E(W\genfrac{[}{]}{0pt}{}{z}{j}_q)=q^jg_\psi^{-n}M_j$.
It follows that $\mathbb E(W F_k(z))\to0$ for fixed $k$.
Using \eqref{eq:error} and letting $k$ increase shows that the
two nonsingular determinant classes have equal limiting density.
Exactly the square class gives the dot product.
\end{proof}

\subsection{Asymptotic class count for step one}

Now we state the main result of this section.

\begin{theorem}\label{thm:full}
Let $B_{q,n,\ell}$ be the number of rank-Clifford classes of
stabilizer codes whose checks lie in the single classical orbit of
the step-one Gabidulin code described in Theorem~\ref{thm:paircriterion}.
For fixed $q=p^e$, $2\le\ell<m$, $n=2m$ and $s=m-\ell\to\infty$,
\[
 \boxed{\displaystyle
 B_{q,n,\ell}\sim\epsilon_q a_\infty\frac{q^{ns}}{en}.}
\]
The proportion represented by $H(y)=H_m y^{q^m}$ tends to one.
\end{theorem}
\begin{proof}
For middle support only, fix one nonzero $H_m$ with
$H_m^{q^m}=-H_m$. Any two such values differ by a factor in
$\F_{q^m}^*$. Thus for every $\lambda,v$ the second relation of
\eqref{eq:both} can be solved for $\alpha$ by norm surjectivity.
The first relation acts on $\mathcal W_s$ with parameters
$(d,\lambda,v)$ modulo $(d,\lambda)\mapsto(bd,b^2\lambda)$,
$b\in\F_q^*$. This group has order $en(q^n-1)$.
The dot-product condition is preserved under basis changes,
field automorphisms and scalars. Indeed, $n$ is even, so scaling
preserves the determinant square class in odd characteristic.
In characteristic two it preserves nonalternation.
For $v\ne0$ each free coefficient has at most $q^{n/2}$ fixed
values. For $v=0$ a nonidentity scalar pair with $d\in\F_q^*$
fixes only zero. Otherwise $d^{q^t}=\lambda/d$ on nonzero
coefficients, allowing at most $\lceil(s+1)/2\rceil$ of the
$s+1$ free indices, as in Theorem~\ref{thm:sqasymp}.
After division by the group order, the total contribution from
nonidentity elements is at most $q^{n\lceil(s+1)/2\rceil}$.
This is $o(q^{ns}/(en))$ as $s\to\infty$, uniformly in $n\ge2s+4$.
By Lemma~\ref{lem:density} and the orbit-counting lemma the
middle-support contribution is asymptotic to
$\epsilon_q a_\infty q^{n(s+1)}/(en(q^n-1))$.

It remains to count all other pairs. Put
$S=\{t:P_t\ne0\}$ and $R=\{t:H_t\ne0\}$ on the cyclic group of
order $n$. Both are stable under negation. Their cyclic distance is
at least $\ell$ by \eqref{eq:support}. Colour the occupied positions
according to $S$ or $R$, ignore the blanks, and let $2r$ be the
number of runs of constant colour in cyclic order. Both colours
occur. Record the first and last position of each run, including
singletons, in at most $2n^{4r}$ ways. Fill in all blanks within
each recorded arc with that colour as allowed positions. These
enlarged sets are still stable under negation, since reflection
preserves the coloured runs up to reversal. The gaps between arcs
contain at least $2r(\ell-1)$ positions in total.

Each pair of opposite indices contributes at most $n$ free
coordinates over $\F_q$. The middle term contributes $m$ to
either colour, and the zero index contributes $n$ to $S$ if
present and nothing to $R$. Separating the two cases for $P_0$
gives an upper bound on the dimension of the allowed lists of
\[
 n(s+1)-n(r-1)(\ell-1)+m\,\mathbf1_{P_0\ne0}.
\]
This bound already includes choices of internal blanks, because
a coefficient in an allowed position may be zero.

Use just the scalar action $v=0$, $\lambda=1$, of order
$(q^n-1)^2$ before factoring out its kernel.
There is a $t\in R$ different from $0,m$.
A stabilizing $\alpha$ then satisfies $\alpha^{1+q^t}=1$.
For $a=\gcd(n,t)$ the number of solutions is at most two if
$n/a$ is odd, and is $q^a+1$ otherwise by the norm-one argument
above. In the latter case $n/a\ge4$, so there are at most
$q^{n/4}+1$ values of $\alpha$ fixing $H$ in either case.
If $P_0\ne0$, at most two values of $d$ fix $P$, since $d^2=1$.
If $P_0=0$, any occupied index of $S$ bounds the number of such
$d$ by $q^m+1$. The stabilizer of the pair is the product of
these two scalar stabilizers.

The scalar action preserves the supports. When $P_0\ne0$, the
list count has an extra factor $q^m$ and the bound for $d$ is two.
When $P_0=0$, this factor is absent and the bound for $d$ is
$q^m+1$. In either case, including the factor $q^{n/4}+1$ for
$\alpha$ and dividing by $(q^n-1)^2$ gives
$O_q(q^{ns-n/4-n(r-1)(\ell-1)})$ classes per record.
Summing over the records gives
\[
 O_q\left(q^{ns-n/4} n^4
       \sum_{r\ge1}(n^4 q^{-n(\ell-1)})^{r-1}\right).
\]
This is $o(q^{ns}/n)$ for $\ell\ge2$. Since \eqref{eq:both}
preserves the support of $H$, the two contributions are disjoint.
\end{proof}

For $n=4h$, $m=2h$, $\ell=h$, the main term is
$\epsilon_q a_\infty q^{4h^2}/(4eh)$. Allowing arbitrary output
bases thus increases the count by an asymptotic factor of
$\epsilon_q q^{2h}$ over the fixed trace model of Section~\ref{sec:sq}.

\subsection{Binary counts with both bases free}\label{sec:finite}
For a check of the difference between the two models, we enumerate
the isotropic members of the full binary orbit for $n=8$, $m=4$, $\ell=2$. In characteristic
two, $P_0\ne0$ is necessary. Over $\F_2$, the scalar $d$ in
\eqref{eq:both} normalizes $P_0$ to $1$ uniquely, and
$\lambda=1$. Thus we may first divide the $H$-lists by the
$\alpha$-action, then let Frobenius act simultaneously on these
orbits and the normalized $P$-lists. This gives
\[
 B_{2,8,2}=233+83+3484+15=3815.
\]
The $238$ classes of the fixed trace family are included.

For reproducibility the table gives the numbers of cycles of lengths
$1,2,4,8$ in that order. A set $I$ in the first column lists the
permitted independent indices of $P$ in addition to $0$.
The entries at opposite positions are then determined. The second
column counts Frobenius cycles on scalar orbits of $H$ for which the
permitted set is exactly $I$. The third counts Frobenius cycles on
nonsingular normalized $P$ with $P_t=0$ for every $t$ outside
$\{0\}\cup I\cup(-I)$. The coefficients $P_t$ with $t\in I$ may be zero.
\[
\begin{array}{c|r|r|r}
 I & H\text{ cycles} & P\text{ cycles} & \text{joint classes}\\ \hline
 \varnothing &(2,3,26,202)&(1,0,0,0)&233\\
 \{1\}&(1,1,1,0)&(2,0,1,10)&83\\
 \{1,2\}&(1,0,0,0)&(4,2,26,3452)&3484\\
 \{4\}&(0,0,1,0)&(1,1,3,0)&15
\end{array}
\]
To obtain the table, use $w^8=1+w^2+w^3+w^4$ over $\F_2$.
Run through $H_2,H_3\in E$, $H_4\in\F_{16}$ and mark all scalar
images of each unmarked list. Test nonsingularity on the power basis
as in Section~\ref{sec:sqsharp}. This gives $1\,740$ scalar orbits of nonsingular $H$-lists.
Squaring and reducing to the marked representatives gives their cycles.
For each cycle the set $I$ consists of $t\in\{1,2,3,4\}$ for which
$H_{t-1}=H_t=H_{t+1}=0$. In particular $I=\{4\}$ occurs when
$H_t=0$ for $t\ne2,6$. This disconnected possibility must be included.
Enumerate $P_t\in E$ for $t\in I$, using $\F_{16}$ for $t=4$.
Test invertibility in the same way and record the cycles under squaring.
A pair of cycles of lengths $a,b$ gives $\gcd(a,b)$ joint classes,
since each joint cycle has length $\operatorname{lcm}(a,b)$.
For $n=6$, $m=3$, $\ell=2$, the same procedure with $w^6=1+w$
gives two fixed-trace classes and six classes with both bases free.

\subsection{Changing the Gabidulin step}\label{sec:step}
For an integer $a$ prime to $n$ let
$I_a=\{0,a,\ldots,(\ell-1)a\}\subset\mathbb Z/n\mathbb Z$.
Use these exponents in place of the consecutive ones in
$C_{\pi,g}$, with arbitrary input and output bases.
Gabidulin codes with a step prime to the length were introduced in
\citep{kshevetskiy05}. For $1<\ell<n-1$ the classical inequivalence of two steps
$a$ and $b$ with $b\not\equiv\pm a\pmod n$ follows from \citep[Theorem~4.8(a)]{lunardon18} with
both twists zero. In exchanged trace-dual bases transposition
replaces step $a$ by $-a$, so the same exclusion holds when
transposition is allowed. This implies the separation in the next
proposition by Theorem~\ref{thm:group}. We include a
direct proof.

\begin{proposition}\label{prop:step}
Suppose $2\le\ell<m$ and $a,b$ are units modulo $n$. The
step-$a$ and step-$b$ families give the same rank-Clifford classes
if $b\equiv\pm a\pmod n$. Otherwise their classes are disjoint.
For $\ell=1$ all steps give the same family.
\end{proposition}
\begin{proof}
The case $\ell=1$ is immediate. Reversing the step and replacing
$g$ by $g^{[a(\ell-1)]}$ gives exactly the same evaluation space.
Conversely suppose two checks are equivalent. In the multiplication
field argument of Theorem~\ref{thm:sqcriterion}, order the Frobenius
rows by the step of the corresponding code. Testing the first and
last rows in this order leaves only multiplication maps, since
$2\ell-2<n$. Thus the map on field values has the form
$x\mapsto d x^{p^j}$. Absorbing the right factor and this Frobenius
into the source basis gives two bases $w,h$ with
\[
 \sum_{i\in I_a} E w^{[i]}=\sum_{i\in I_b} E h^{[i]}.
\]
Expand $h$ in the $n$ Frobenius rows of $w$ and write $U$ for
the support of its coefficients. The rows $h^{[i]}$ for $i\in I_b$
have respective supports $U+i$, so $U+I_b\subseteq I_a$.
Taking any $t\in U$ gives $t+I_b=I_a$ by cardinality. Consequently
$|I_a\cap(I_a+b)|=\ell-1$. Multiplication of the indices by $a^{-1}$
reduces this to an interval of length $\ell<n/2$. Its intersection
with a nonzero translate has size $\ell-1$ only for translations
by $1$ or $-1$. This proves the claim.
\end{proof}

For example, let $q=2$, $n=8$ and $\ell=2$, and use the exponents $0$
and $3$ with $P(y)=y$ and $H(y)=y^{16}$. The pairing formula in the
proof of Theorem~\ref{thm:paircriterion}, used with these exponents,
shows that the checks are isotropic, since the coefficients of $H$ at
$0$, $3$ and $5$ are zero. A nonzero map $x\mapsto a_0x+a_1x^8$ of
$\F_{256}$ has at most one nonzero root, as
$\gcd(7,255)=1$. Hence the checks form an MRD space of minimum rank
$7$, and Lemma~\ref{lem:mrd} gives a $[[32,16]]_2$ code with $d_R=3$.
By Proposition~\ref{prop:step} it is in none of the $3815$ classes of
Section~\ref{sec:finite}.

In fact we can count the classes of the isotropic members of the
whole orbit of step three. In the proof of
Theorem~\ref{thm:paircriterion} order the Frobenius rows by multiples
of $3$ modulo $8$, as in Proposition~\ref{prop:step}. The pairing
uses $H_{t+3(j-i)}$ in place of $H_{t+j-i}$ in \eqref{eq:support},
whereas \eqref{eq:both} is unchanged. Run through $H_1,H_2\in E$
and $H_4\in\F_{16}$. The four rows of the table in
Section~\ref{sec:finite} now have permitted sets
$\varnothing,\{3\},\{2,3\},\{4\}$, respectively, with the same
cycle counts.

For a second computation, normalize $P_0=1$. For each $v$, count
the admissible nonsingular pairs fixed by \eqref{eq:both} with
$d=\lambda=1$, sum over $\alpha\in E^*$ and divide by $255$.
This counts fixed pairs after taking scalar orbits on $H$.
For $\gcd(v,8)=8,4,2,1$ we obtain $30\,118,326,22,8$, respectively,
for either step. Thus the isotropic members of each orbit give
\[
 (30118+326+2\cdot22+4\cdot8)/8=3815
\]
classes. The units modulo $8$ are $\pm1,\pm3$. By
Proposition~\ref{prop:step} the union over all Gabidulin steps
therefore gives exactly $7630$ rank-Clifford classes. In particular
there are at least $7630$ optimal binary $[[32,16]]$ codes of rank
distance three up to rank-Clifford equivalence.

\section{Paired twists and the linear span of the checks}\label{sec:general}
In this section we consider rectangular label matrices. We construct
the paired twists, and under a degree condition on the norm of the
twist we prove that they give optimal codes
(Theorem~\ref{construction}).
In the paired construction we can have an isotropic check space
whose $\F_q$-linear span is nondegenerate. We use this property to
distinguish the construction from the preceding ones.

The Gabidulin checks of Sections~\ref{sec:sq} and~\ref{sec:all}
are $\F_q$-linear.
When the checks are only additive, their $\F_q$-span retains
information about equivalence. For a check space $C$ put
\[
 W(C)=\Span_{\F_q} C,\qquad
 \rad W(C)=W(C)\cap W(C)^\perp.
\]
For this linear span the orthogonals for the absolute trace and
for the $\F_q$-valued form $b$ coincide by trace duality.

Longobardi et al.\ \citep[Lemma~6.1(i)]{longobardi26} use the dimension
of the linear span as an invariant for additive rank-metric codes
in the square case. For the Pauli pairing we also consider the
radical of this span.
The next proposition gives the properties of these invariants.

\begin{proposition}\label{prop:span}
Suppose $n,2m\ge2$. The dimension of $W(C)$ over $\F_q$ is a classical invariant.
The dimension of $\rad W(C)$ is a rank-Clifford invariant.
On every layout the checks lie in an $\F_q$-linear isotropic space exactly when
$\rad W(C)=W(C)$.
\end{proposition}
\begin{proof}
After removing a translation, a classical equivalence is semilinear
and takes one span onto the other. In the Clifford case the map also
preserves the traced form by Theorem~\ref{thm:group} and therefore
transports the radical. The last assertion follows since every linear space
containing $C$ contains $W(C)$.
\end{proof}

Over a prime field all additive checks are linear. Over a proper
extension, even genuinely additive checks may lie in a linear
isotropic space. In \citep[Section~5]{matsumoto26}, the single-twist
checks lie in the order-$(\ell+1)$ untwisted space for the chosen
evaluation points in the first orientation, and in the order-$m$
untwisted space in the second. We now seek optimal checks for
which the radical of the linear span is zero.

\subsection{Norm conditions and evaluation bases}
In Sections~\ref{sec:general} and~\ref{sec:conj} we use $H$ for
the input field and $s$ for the Frobenius step. They replace the
notation for the alternating polynomial and $m-\ell$, respectively.
Put $q=q_0^u$ with $q_0$ a power of a prime $p$ and $u\ge3$ odd.
Let $n,m,\ell,s,j$ be positive integers with $n\mid m$, $u\nmid m$
and $1\le\ell<n/2$. We use the fields
\[
 E=\F_{q^{2m}},\quad H=\F_{q^n}\subseteq\F_{q^m},
 \quad K_0=\F_{q_0^{2m}}.
\]
Write $\bar x=x^{q^m}$, $\sigma(x)=x^{q^s}$ with $\gcd(s,2m)=1$,
and $\tau(x)=x^{q_0^{2mj}}$ with $\gcd(j,u)=1$.
Then $\tau$ generates $\Gal(E/K_0)$ and acts on $\F_q$ with odd
order $u/\gcd(u,2m)>1$. The bar involution fixes $H$ pointwise and
acts by the $q_0^m$th power on $K_0$.

The following lemma provides the twist $\eta$ which we use.

\begin{lemma}\label{lift}
If $c\in K_0^*$ and $c\bar c=-1$, then there is an $\eta\in E^*$ with
\begin{equation}\label{norm}
 \eta\bar\eta=-1,\qquad N_{E/K_0}(\eta)=c.
\end{equation}
One can choose $c$ of degree $2m$ over $\F_{q_0}$. For such $c$,
\[
 [H(c):H]=D_0:=2m/\gcd(2m,un),\qquad
 N_{H(c)/H}(c)=(-1)^{D_0/2}.
\]
\end{lemma}
\begin{proof}
Take $c$ of order $q_0^m+1$ in even characteristic and $2(q_0^m+1)$ in odd
characteristic for the full-degree assertion. These orders divide
$q_0^{2m}-1$ and exceed the order of the multiplicative group of any
proper intermediate field. For an arbitrary allowed $c$, let $z$
generate $E^*$ and write $c=N_{E/K_0}(z)^a$.
Let $\epsilon=0$ in characteristic two and $\epsilon=1/2$ otherwise.
The equation on $c$ gives $a\equiv\epsilon(q_0^m-1)\pmod{q_0^m-1}$.
The conditions on $\eta=z^v$ are
\[
 v\equiv \epsilon(q^m-1)\pmod{q^m-1},\qquad
 v\equiv a\pmod{q_0^{2m}-1}.
\]
The moduli have gcd $q_0^m-1$ and $u$ is odd, so the congruences agree
modulo the gcd. For full degree, $H(c)=HK_0$. The degree follows
from the sizes of finite subfields. The bar involution is nontrivial
on $K_0$ and fixes $H$, so $D_0$ is even. Taking the norm first to
its fixed field gives $c\bar c=-1$, proving the last formula.
\end{proof}

Fix $c,\eta$ satisfying \eqref{norm}, with $c\in K_0^*$ and
$c\bar c=-1$. We specify the required degree of $c$ in each result.
Choose $\gamma\in H^*$ so that $\Tr_{H/\F_q}(\gamma xy)$ admits
an orthonormal basis $(h_k)_{k=1}^n$ of $H$ over $\F_q$, and fix
one such basis. In odd characteristic choose $\gamma$ to give a
square Gram determinant. This is possible as in
Section~\ref{sec:sq}, by norm surjectivity.
If $n$ is odd we may take $\gamma=1$,
since the determinant of the Moore matrix of any basis is fixed by
Frobenius, which cycles the rows with positive sign. In even
characteristic take $\gamma=1$. The form is nonalternating because
$\Tr(x^2)=\Tr(x)^2$. Split off unit vectors, scaling by square roots.
If an alternating summand remains, each hyperbolic pair $a,b'$ in
it together with a perpendicular unit vector $e_0$ may be replaced
by the orthonormal triple $e_0+a,e_0+b',e_0+a+b'$.

Put $v_i=(\sigma^i(h_k))_{k=1}^n$, $B_i=\sigma^i(\gamma)^{-1}$
for $0\le i<n$. Expanding the trace in the orthonormality relations gives
\[
 \sum_{i=0}^{n-1}B_i^{-1}v_i^T v_i=I_n.
\]
Inverting the square matrix with rows $v_i$ gives
$v_i\bar v_j^T=\delta_{ij}B_i$, since the bar fixes $H$. Let $D_1,D_2$ be the diagonal
matrices with entries $B_i,B_{i+\ell}$ respectively, $0\le i<\ell$.
Take
\begin{equation}\label{mix}
 A\in\GL_\ell(H),\qquad A D_2 A^T=\tau(D_1).
\end{equation}
One choice is $A=\operatorname{diag}(\xi_i)$ with
$\xi_i^2=\tau(B_i)/B_{i+\ell}$. Each quotient is a square since
both maps on $B_i$ preserve square classes. In particular,
one may use $\xi_i=B_i^{(q_0^{2mj}-q^{s\ell})/2}$, with integral
exponent since both powers have the same parity. When $\gamma=1$ the
condition is $AA^T=I_\ell$.

Choose $\delta\in K_0^*$ with $\bar\delta=-\delta$, taking $1$
in even characteristic. In odd characteristic we may take
$y-\bar y$ for $y\in K_0\setminus\F_{q_0^m}$.
The form $\Tr_{E/\F_q}(\delta x\bar y)$ is nonsingular by trace
duality and alternating by taking the trace to $\F_{q^m}$ first.
Express each entry of a vector in $E^n$ as a row in symplectic
coordinates for this form, obtaining a matrix $M(x)$ of size
$n\times 2m$. Matrix rank equals the dimension over $\F_q$ spanned
by the entries of $x$. Commutation of Pauli labels is tested by
\[
 [M(x),M(y)]=\Tr_{E/\F_p}(\delta x\bar y^T).
\]
This is the traced form of Section~\ref{sec:ambient} by transitivity.

\subsection{Paired checks and the MRD chain}

For $a=(a_0,\ldots,a_{\ell-1})\in E^\ell$ put
\begin{equation}\label{word}
 w(a)=\sum_{i=0}^{\ell-1}a_i v_i+
       \eta\sum_{i=0}^{\ell-1}(\tau(a)A)_i v_{\ell+i},
 \qquad C(j,\eta,A)=\{M(w(a)):a\in E^\ell\}.
\end{equation}

For diagonal $A$ and any allowed $j$ the second block is the sum of the
terms $\eta\xi_i\tau(a_i)v_{i+\ell}$. A general $A$ mixes the
transformed coefficients. By \eqref{mix} the map $x\mapsto xA$ is an
isometry from the form with Gram matrix $\tau(D_1)$ to the form with
Gram matrix $D_2$. For $\gamma=1$ both matrices are the identity.
For $\ell=1$ the entries of $w(a)$ are the values at the $h_k$ of the
polynomial $ax+\eta A_{00}a^{q_0^{2mj}}x^{q^s}$ as in \citep[Theorem~7]{otal17}, with
$h=2mj$ in the notation there. We evaluate only on $H$ and do not
require the full-length norm condition of that construction.

Any trace model with a nonzero anti-invariant coefficient can
be put in this form. Indeed, given
$\Delta\in E^*$ with $\bar\Delta=-\Delta$, choose $r\in E^*$
with $r\bar r=\Delta/\delta\in\F_{q^m}^*$ by norm surjectivity.
Multiplication by $r$ identifies the $\Delta$-form with the
$\delta$-form. A twist $\eta_0$ satisfying
$\eta_0\bar\eta_0=-\tau(\Delta)/\Delta$ is then replaced by
$\eta=r\eta_0/\tau(r)$, so $\eta\bar\eta=-1$ and
$N_{E/K_0}(\eta)=N_{E/K_0}(\eta_0)$. This applies in particular
to the coefficient $\Delta=(\theta^2-\bar\theta^2)^{-1}$
of \citep[Section~4]{matsumoto26} for $\theta\in E$ with
$\theta^2\ne\bar\theta^2$.

First we give a sufficient degree condition on the norm of the twist.

\begin{theorem}\label{construction}
Assume $[H(c):H]>\ell$. The check space $C=C(j,\eta,A)$ is $\F_{q_0}$-linear, isotropic
for $[\ ,\ ]$, and has size $q^{2m\ell}$. Its $\F_q$-span has
dimension $4m\ell$ and zero radical. In particular, no $\F_q$-linear
isotropic subspace contains $C$. For $0\le t\le n-2\ell$ put
\[
 C_t=C+M\left(\bigoplus_{i=n-t}^{n-1}Ev_i\right).
\]
Every $C_t$ is an additive maximum rank distance code with
minimum rank $n-\ell-t+1$, and $C_{n-2\ell}=C^\perp$.
In particular $C$ gives an optimal $[[mn,m(n-2\ell)]]_q$
stabilizer code of rank distance $\ell+1$.
\end{theorem}
\begin{proof}
The Moore rows are independent over $E$, giving the asserted size
and $|C_t|=q^{2m(\ell+t)}$. The pairing inside the absolute trace for two
words in \eqref{word} can be computed with
$z=\delta aD_1\overline{a'}^T$. By \eqref{mix}, $\bar A=A$,
$\tau(\delta)=\delta$ and $\eta\bar\eta=-1$, we have
\[
 \delta w(a)\overline{w(a')}^T
 =z+\delta\eta\bar\eta\,\tau(a)A D_2 A^T\tau(\overline{a'})^T
 =z-\tau(z).
\]
Its absolute trace vanishes.
The extra rows in $C_t$ are perpendicular to both blocks, so
$C_t\subseteq C^\perp$ with equality at the last step by size.

Take $\rho\in\F_q$ moved by $\tau$. Since $A$ is invertible,
the differences
\[
 w(\rho a)-\rho w(a)=(\tau(\rho)-\rho)\eta
  \sum_{i=0}^{\ell-1}(\tau(a)A)_i v_{\ell+i}
\]
fill the entire second block. Subtraction
then gives the first block as well. The resulting span is the
orthogonal sum of the $M(Ev_i)$ for $0\le i<2\ell$, each
nondegenerate by trace duality. Hence no $\F_q$-linear isotropic
space contains $C$.

A word of $C_t$ is the evaluation on $(h_k)$ of a map $H\to E$
given by
\[
 f(x)=\sum_{i=-t}^{-1} z_i \sigma^i(x)
       +\sum_{i=0}^{\ell-1} a_i \sigma^i(x)
       +\eta\sum_{i=0}^{\ell-1}(\tau(a)A)_i\sigma^{\ell+i}(x).
\]
Suppose a nonzero word has rank at most $n-\ell-t$.
Choose $\ell+t$ independent elements of the kernel over $\F_q$.
Their evaluation matrix on the consecutive powers $-t,\ldots,\ell-1$
is invertible over $H$. Indeed, after applying $\sigma^{-t}$, the
points remain independent over
$\F_{q^s}$ in the compositum because $\gcd(n,s)=1$.
A row relation would yield a nonzero linearized polynomial of degree
at most $q^{s(\ell+t-1)}$ vanishing on their $\F_{q^s}$-span of size
$q^{s(\ell+t)}$.
Let $U$ be this square evaluation matrix, with one row for each
exponent $-t,\ldots,\ell-1$, and let $U_1$ use the same points and
exponents $\ell,\ldots,2\ell-1$. The kernel equations are
\[
 (z_{-t},\ldots,z_{-1},a_0,\ldots,a_{\ell-1})U=-\eta\tau(a)A U_1 .
\]
Multiply by $U^{-1}$ and take the last $\ell$ coordinates.
We get $a=\eta\tau(a)B$, where $B$ consists of the last $\ell$
columns of $-AU_1U^{-1}$ and has entries in $H$.
Here $a\ne0$, since otherwise all $z_i$ vanish. Iteration gives
\[
 a=c\,a\,\tau^{u-1}(B)\cdots\tau(B)B.
\]
Thus $c^{-1}$ is an eigenvalue of an $\ell\times\ell$ matrix over
$H$, contradicting $[H(c):H]>\ell$. Equality in the rank bound follows
by projecting onto $\ell+t-1$ rows. There are fewer images than
words, so a nonzero difference vanishes on these rows.

Applying Lemma~\ref{lem:mrd} to $C=C_0$ gives the quantum parameters
and optimality. Since $n>2\ell$, the inclusion $C\subsetneq C^\perp$
is strict.
\end{proof}

\paragraph{Failure at $c=1$.}
Take $q_0=2$, $u=3$, $n=m=4$, $\ell=s=j=1$,
$\gamma=\delta=\eta=1$ and $A=(1)$. Here $q=8$ and $c=1$.
The checks evaluate $ax+\tau(a)x^8$ on the basis $(h_k)$ of $H$.
They are isotropic by the calculation above, and a nonzero check has
rank at least three. Put $y_k=\Tr_{H/\F_8}(h_k)$. Expanding $1$ in
the orthonormal basis gives $\sum_k y_k h_k=1$ and hence
$\sum_k y_k h_k^8=1$. Thus $M(y)$ has rank one and pairs with
each check to give $\Tr_{E/\F_2}(a+\tau(a))=0$. It lies in
$C^\perp\setminus C$, so $d_R=1$.

We return to the hypotheses of Theorem~\ref{construction}.

\begin{corollary}\label{separate}
When $2m/\gcd(2m,un)>\ell$, the choices $j=1$ and diagonal $A$
with $c$ of full degree in Lemma~\ref{lift} give the checks of
Theorem~\ref{construction}.
For every $\ell\ge1$ we can obtain $d_R=\ell+1$ with
$n=2\ell+1$. When $\ell\ge2$, no ambient semilinear equivalence
or ambient rank-distance isometry carries these checks to a code
contained in the expansion of the $E$-span of a fixed set of at most
$\ell+1$ Moore rows.
\end{corollary}
\begin{proof}
The degree formula of Lemma~\ref{lift} gives the first assertion.
For prescribed $\ell$ take $q_0=2$, $s=j=1$, $m=n(\lfloor\ell/2\rfloor+1)$ and any
prime $u>n$. Then $u\nmid m$, $\gcd(2m,un)=n$ and $D_0>\ell$.
Choose the full-degree norm from Lemma~\ref{lift}.
For one common set of at most $\ell+1$ rows the expanded
$E$-span has dimension at most $2m(\ell+1)$ over $\F_q$, strictly less than
$4m\ell$ when $\ell\ge2$. A semilinear equivalence preserves this
dimension. Proposition~\ref{prop:span} proves the assertion for ambient
rank-distance isometries.
\end{proof}

Thus for $\ell\ge2$ the paired checks are classically inequivalent
to the single-twist checks of \citep[Section~5]{matsumoto26} on the same layout.
When $n=2\ell+1$ the nonzero single twist in that construction
would require $n\ge 2\ell+2$. Corollary~\ref{separate} supplies paired checks on such layouts. For $\ell=1$ the dimension
comparison can be inconclusive. Proposition~\ref{prop:span} still
excludes a rank-Clifford equivalence to any checks contained in a
linear isotropic space.

\begin{example}\label{ex:diagonal}
Take $q_0=2$, $u=3$, $q=8$, $s=j=1$, $n=5$, $m=10$, $\ell=2$
and $A=I_2$. Here $D_0=20/\gcd(20,15)=4>2$.
For a full-degree $c$ the paired checks have span of dimension $80$,
while the corresponding untwisted checks of \citep[Section~5]{matsumoto26}
have dimension $40$. Both check spaces define $[[50,10]]_8$ stabilizer codes
of rank distance three. Proposition~\ref{prop:distribution} shows why
the two check rank distributions cannot detect this difference.
\end{example}

\subsection{The degree boundary in odd characteristic}
The proof of Theorem~\ref{construction} used the degree of the
eigenvalue to exclude, at $t=0$, kernels of dimension at least
$\ell$ over $\F_q$ for nonzero checks. At the first excluded degree
we can use the determinant instead.

\begin{theorem}\label{boundary}
Let $p$ be odd, $D_0=\ell$, $e_*=n/\gcd(n,\ell)$ odd, and choose
$c$ of full degree as in Lemma~\ref{lift}. Put
$H_*=\{x\in H:\sigma^\ell(x)=x\}=\F_{q^{\gcd(n,\ell)}}$
and $N_*=N_{H/H_*}$. Thus $[H:H_*]=e_*$ since $\gcd(n,s)=1$.
In addition to \eqref{mix} impose
\[
 P:=\prod_{i=0}^{u-1}\tau^i\bigl(N_*(\det A)\bigr)
       =(-1)^{\ell/2+1}.
\]
Such $A$ exist. The checks in \eqref{word} form an isotropic MRD
code of minimum rank $n-\ell+1$ with nondegenerate $\F_q$-span
of dimension $4m\ell$. The quantum parameters are
\[
 [[mn,m(n-2\ell)]]_q,\qquad d_R=\ell+1.
\]
\end{theorem}
\begin{proof}
Put $Y=\prod_{i<\ell} B_i$. By \eqref{mix},
$(\det A)^2=\tau(Y)/\sigma^\ell(Y)$. Taking $N_*$ and then
multiplying the $u$ conjugates yields $P^2=1$ by telescoping.
Reversing one diagonal sign in the diagonal solution changes $P$
by $(-1)^{e_*u}=-1$.

If a nonzero check had rank at most $n-\ell$, take independent
$x_1,\ldots,x_\ell$ over $\F_q$ in its kernel. With
$U=(\sigma^i(x_k))_{0\le i<\ell,\,1\le k\le\ell}$ the matrix
in the kernel proof is $B=-A\sigma^\ell(U)U^{-1}$.
The product $T=\tau^{u-1}(B)\cdots\tau(B)B$ has eigenvalue $c^{-1}$
of degree $\ell$. Its characteristic polynomial is therefore the
minimal polynomial of $c^{-1}$ over $H$, giving
$\det T=N_{H(c)/H}(c^{-1})=(-1)^{\ell/2}$.
But $\ell$ is even and $N_*(\sigma^\ell(\det U)/\det U)=1$.
Hence $N_*(\det T)=P$. On the other hand,
$N_*((-1)^{\ell/2})=(-1)^{e_*\ell/2}=(-1)^{\ell/2}$
since $e_*$ is odd, a contradiction.

The size, commutation and span arguments of
Theorem~\ref{construction} still apply. The check minimum is exactly
$n-\ell+1$ since projection onto any $\ell-1$ rows cannot
be injective by cardinality. Lemma~\ref{lem:mrd}
gives the dual distance and the optimal quantum parameters.
\end{proof}

\paragraph{Two examples.}
Take $q_0=3$, $u=3$, $n=m=5$, $s=j=1$ and $\ell=2$.
Here $D_0=2$ and we may take $\gamma=1$, $A=I_2$.
For a generator $z$ of $E^*$ put
\[
 c=N_{E/K_0}(z)^{121},\qquad \eta=z^{1757740985}.
\]
The order of $c$ is $59048/121=488$. The exponent of $\eta$ reduces
to $121$ modulo $59048$ and to $7174453$ modulo $14348906$.
We obtain a $[[25,5]]_{27}$ code of rank distance three.
For $q_0=3$, $u=5$, $n=m=6$, $\ell=2$, $s=j=1$,
we have $D_0=2$ and $e_*=3$. The weighted construction gives
$[[36,12]]_{243}$ with rank distance three.
More generally, take any even $\ell\ge2$, odd $n>2\ell$,
$m=n\ell/2$ and odd $u\ge3$ coprime to $2m$. Then
$\gcd(2m,un)=n$, $D_0=\ell$ and $n/\gcd(n,\ell)$ is odd.
Theorem~\ref{boundary} therefore applies.

\section{Unweighted paired checks at step one in characteristic two}\label{sec:conj}

In this section, for fixed $j$, we determine when two unweighted
paired twists in characteristic two are equivalent
(Theorem~\ref{classification}), and we count the classes for each
norm orbit (Corollary~\ref{count}). For different generators we
obtain a necessary congruence on their indices.

Throughout this section $p=2$, $s=1$, $\gamma=\delta=1$ and
$[H(c):H]>\ell$. Thus $\sigma(x)=x^q$ and the allowed matrices
are $\mathcal O_\ell(H)=\{A\in\GL_\ell(H):AA^T=I_\ell\}$.
This is the isometry group of a bilinear form. We impose no
quadratic form.

In Section~\ref{sec:all}, a single classical orbit split into
many rank-Clifford classes. Here, for fixed $j$, the necessary conditions
obtained from the classical map suffice to construct a map preserving
commutation as well.

\subsection{Simultaneous Frobenius conjugacy for fixed $\tau$}

The following theorem is the main result of this section.

\begin{theorem}\label{classification}
Fix $q_0,u,n,m,\ell$ and the bases above. Put
$c=N_{E/K_0}(\eta)$ and $c'=N_{E/K_0}(\eta')$. Suppose
$[H(c):H]>\ell$ and $[H(c'):H]>\ell$. For a fixed $j$, classical
equivalence and rank-Clifford equivalence of $C(j,\eta,A)$ and
$C(j,\eta',A')$ are both equivalent to the existence of a single
automorphism $\rho$ of $E$ over $\F_2$ with
\begin{equation}\label{criterion}
 c'=\rho(c),\qquad A'=\rho(A).
\end{equation}
For possibly different indices $j,j'$, either equivalence requires
$\tau|_H=\tau'|_H$, or equivalently
\[
 j\equiv j'\pmod{u/\gcd(u,2m/n)},
 \qquad \tau'(x)=x^{q_0^{2mj'}}.
\]
In particular $j\equiv j'\pmod u$ is necessary if
$\gcd(u,2m/n)=1$.
\end{theorem}
\begin{proof}
\emph{Recovering the blocks.}
Since $2\le n<2m$, a classical equivalence has the form
$X\mapsto L X^\nu R+X_0$ with invertible factors and
$\nu\in\Gal(\F_q/\F_2)$ by Section~\ref{sec:ambient}.
We remove the translation since $X_0$ belongs to the additive target. The remaining map
is semilinear on the span. Identify matrices with linear maps
$H\to E$ via the images of $(h_k)$. The two blocks of the span
are the maps supported on $I=\{0,\ldots,\ell-1\}$ and $I+\ell$
respectively, with exponents taken modulo $n$.
Our checks form the graph of an invertible semilinear map $\varphi$
from the first block to the second with companion
$r=\tau|_{\F_q}$. Use $\varphi',r'$ for the target.

The ambient map carries $W(C)$ onto $W(C')$. On these spans write it as
$(x,y)\mapsto(U_{11}x+U_{12}y,U_{21}x+U_{22}y)$.
Preservation of the graph gives
\[
 U_{21}x+U_{22}\varphi(x)=\varphi'(U_{11}x)+\varphi'(U_{12}\varphi(x)).
\]
Replace $x$ by $\alpha x$ for all $\alpha\in\F_q$. After the common
companion $\nu$ is removed, the four scalar functions have indices
$1,r,r',r'r$. Distinct field automorphisms are independent as
functions, by the polynomial root bound for distinct powers of two.
Since $r,r'$ have odd order greater than one, either $r'=r$ and
$U_{21}=U_{12}=0$, or $r'=r^{-1}$ and $U_{11}=U_{22}=0$. In any
other case all four blocks would vanish.

\emph{Recovering the exponents.}
In the map description the ambient transformation is
$f\mapsto S\circ f\circ T$, where $S:E\to E$ and $T:H\to H$
are invertible semilinear maps with inverse companions over $\F_q$.
Indeed, in row coordinates, $S$ takes $y$ to $y^\nu R$ and
$T$ takes $x$ to $(xL)^{\nu^{-1}}$. Write, for a lift $x\mapsto x^{2^v}$ of the companion of $S$,
\[
 S(y)=\sum_{a=0}^{2m-1}s_a y^{2^v q^a},\qquad
 T(x)^{2^v}=\sum_{b'=0}^{n-1} t_{b'} x^{q^{b'}}.
\]
These expansions follow from independence of the field powers and
dimension. We may test each monomial $zx^{q^i}$ in the span
separately. Each pair $s_at_{b'}\ne0$ contributes
$s_a z^{2^v q^a}t_{b'}^{q^{i+a}}$ at position $i+a+b'$.
For a fixed position and a fixed $a$ there is only one possible
$b'$. As $z^{2^v}$ ranges over $E$, its distinct $q$-powers
with indices from $0$ to $2m-1$ are linearly independent as
functions, so cancellation for all $z$ is impossible.
Every active shift $a+b'$ must therefore send the two intervals
to their prescribed images. A nonempty proper cyclic interval
has trivial translation stabilizer, as it has a unique point whose
predecessor lies outside. Exchange would require both shifts $\ell$
and $-\ell$ to coincide modulo $n$, impossible since $2\ell<n$.
Hence $r'=r$. Every active shift is zero, so
$T$ has just one term and all active indices $a$ of $S$ coincide
modulo $n$. Consequently $S$ is semilinear over $H$ with companion
$\kappa$, and each coefficient $z$ at position $i$ becomes
$S(z)\sigma^i(w)$, where $w=t_{b'}^{q^a}\in H^*$ is independent
of the active $a$.

\emph{Recovering the mixing matrix.}
Put $D=\operatorname{diag}(\tau'(\sigma^i(w)))$ and
$D'=\operatorname{diag}(\sigma^{\ell+i}(w))$ for $0\le i<\ell$.
Using just one free coefficient $z$ at position $i$, comparison
at position $\ell+k$ gives
\[
 S(\eta\tau(z))\,\kappa(A_{ik})D'_{kk}
   =\eta'\tau'(S(z))D_{ii} A'_{ik}.
\]
A nonzero entry of $A$ gives $h\in H^*$ with
$S(\eta\tau(z))=h\eta'\tau'(S(z))$ for all $z$. Replacing $z$
by $xz$, $x\in H$, and using $H$-semilinearity gives
$\kappa\tau(x)=\tau'\kappa(x)$. The automorphisms of $H$ commute,
so $\tau|_H=\tau'|_H$. This means $un\mid 2m(j-j')$, giving
the stated congruence since $n\mid m$.

For the rest of the proof fix $j'=j$. Substitution gives
\[
 D A'=h\kappa(A)D',\qquad
 D^2\kappa(A)=h^2\kappa(A)(D')^2 .
\]
Multiplying the first identity by its transpose gives
$D^2=h^2\kappa(A)(D')^2\kappa(A)^T$ by orthogonality,
which proves the second. At each nonzero entry of
$\kappa(A)$ the equality of the squared factors forces equality
of the factors in characteristic two. Therefore $A'=\kappa(A)$.

Iterating the equation for $S$ gives $S(cz)=h_0c'S(z)$ with
$h_0=\prod_{i=0}^{u-1}\tau^i(h)\in H^*$. Conjugating multiplication
operators by $S$ thus induces a field isomorphism
$H(c)\to H(c')$ acting as $\kappa$ on $H$ and taking $c$ to $h_0c'$.
The two finite subfields coincide by cardinality, so this isomorphism
extends to a power $\rho$ of Frobenius on $E$. Since
$c\bar c=c'\bar c'=1$ and $H\subseteq\F_{q^m}$, we have $h_0^2=1$.
Thus $h_0=1$, giving \eqref{criterion}.

\emph{Lifting the converse.}
Suppose \eqref{criterion} holds. Put
$Z=\{z\in E^*:z\bar z=1\}$, of order $q^m+1$. We have
\[
 \{z/\tau(z):z\in Z\}=Z\cap\ker N_{E/K_0},\qquad
 |Z\cap\ker N_{E/K_0}|=\frac{q^m+1}{q_0^m+1}.
\]
Indeed the map $z\mapsto z/\tau(z)$ on $Z$ has kernel
$Z\cap K_0^*$ of order $q_0^m+1$. Its image lies in the stated
intersection. By Lemma~\ref{lift} the norm on $Z$ maps onto
$Z\cap K_0^*$, so the two sets have the same order.
Now $\eta'/\rho(\eta)$ belongs to $Z$ and has norm $c'/\rho(c)=1$.
Choose $z\in Z$ with $\eta'=z\rho(\eta)/\tau(z)$.
In the fixed bases the labels are the
$\F_q$-linear maps $f$ from $H$ to $E$. The transformation
\[
 f(x)\longmapsto z\,\rho\bigl(f(\rho^{-1}(x))\bigr)
\]
sends every such $f$ to an $\F_q$-linear map, and it is an additive
bijection of the whole label space. It preserves each block and the rank. With
$a'=z\rho(a)$, the second block transforms as
\[
 z\rho\bigl(\eta\tau(a)A\bigr)=\eta'\tau(a')A'.
\]
Thus it maps the source graph onto the target graph.
On the input space $\rho^{-1}$ preserves the trace dot product up
to $\rho^{-1}$, and on the output space $z\rho$ preserves the
alternating form up to $\rho$. In the fixed bases the linear
factors are therefore orthogonal and symplectic, respectively.
The absolute trace is invariant under the common field automorphism,
so the label transformation preserves the commutator.

By Theorem~\ref{thm:group} the map lifts to a Clifford operator
taking one stabilizer code to the other.
\end{proof}

\subsection{Counting by norm orbits}
Fix $j,c$, and set $H_c=H\cap\F_2(c)$, $Q=|H_c|$ and $d=[H:H_c]$.
For each $\ell$ write $o_\ell(y)=|\mathcal O_\ell(\F_y)|$ for a
power of two $y$.

Using Theorem~\ref{classification} we count the classes.

\begin{corollary}\label{count}
For fixed $j,c$ the number of classes, under either equivalence, is
\[
 \frac{1}{d}\sum_{a=0}^{d-1}o_\ell\left(Q^{\gcd(a,d)}\right).
\]
Here, with $s_r(y)=y^{r^2}\prod_{i=1}^r (y^{2i}-1)$ and $s_0(y)=1$,
\[
 o_{2r+1}(y)=s_r(y)\quad(r\ge0),\qquad o_{2r}(y)=y^{2r-1}s_{r-1}(y)\quad(r\ge1).
\]
\end{corollary}
\begin{proof}
The restrictions to $H$ of automorphisms fixing $c$ give
$\Gal(H/H_c)$ by the compositum formula. Apply the orbit-counting
lemma to the action in Theorem~\ref{classification}. A matrix fixed
by the $a$th power of $Q$-Frobenius is defined over
$\F_{Q^{\gcd(a,d)}}$.

For the order calculation let $\mathbf{1}$ be the all-ones vector.
Every isometry fixes $\mathbf{1}$, since $x\cdot x=(\mathbf{1}\cdot x)^2$.
In odd dimension $\mathbf{1}$ has norm one and its perpendicular space
is symplectic. A symplectic group in dimension $2r$ has order
$s_r(y)$ by choosing a nonzero vector, a partner pairing to one,
and a symplectic basis in their perpendicular space.
In even dimension choose $f$ with $\mathbf{1}\cdot f=1$, so $f\cdot f=1$.
Then $U=\langle \mathbf{1},f\rangle^\perp$ is symplectic.
The image of $f$ can be any $f+u_0+t \mathbf{1}$ with $u_0\in U$ and
$t\in\F_y$. The images of $x\in U$ are then exactly
$Lx+(u_0\cdot Lx)\mathbf{1}$ for a common $L\in\Sp(U)$, by pairing with $\mathbf{1}$
and the image of $f$. These choices preserve the form and give
the second formula.
\end{proof}

\paragraph{An explicit count.}
Return to the parameters of Example~\ref{ex:diagonal}, now allowing
both generators ($j=1,2$), all admissible mixing matrices and all
twist norms $c$ with $[H(c):H]>2$.
Then $H=\F_{2^{15}}$, $K_0=\F_{2^{20}}$, and the norm values
lie in the group of order $2^{10}+1=1025=5^2\cdot41$.
The two maximal proper subfields of $K_0$ have degrees ten and
four over $\F_2$. Their intersections with the group have orders
one and five. Thus $1020$ elements have degree twenty, and the
four remaining nonidentity elements have degree four. Either
degree gives $[H(c):H]=4$. The identity is excluded.
Since a matrix preserving the dot product fixes the all-ones
vector, for $\ell=2$ the mixing matrices are exactly
\[
 A(x)=\begin{pmatrix}1+x&x\\x&1+x\end{pmatrix},
 \qquad x\in H .
\]
The table counts one generator at a time. The second column counts
Frobenius orbits of norms, and the last column counts matrix orbits
for one representative of each norm orbit.
\[
\begin{array}{c|c|c|c|r}
 [\F_2(c):\F_2]&\text{Norm orbits}&Q&d&\text{Matrix orbits}\\ \hline
 20&51&32&3&(32768+2\cdot32)/3=10\,944\\
 4&1&2&15&(32768+2\cdot32+4\cdot8+8\cdot2)/15=2\,192
\end{array}
\]
As $\gcd(3,20/5)=1$, the two generators yield disjoint classes.
Each gives $51\cdot10\,944+2\,192=560\,336$ classes, so together
they give $1\,120\,672$ classes in the stated family. Restricting to $A=I_2$ gives $2(51+1)=104$ classes.
The calculation concerns ambient equivalence. It gives no count
under unrestricted Clifford operations or isometries defined only
on the check spaces.

\section*{Declarations}
\noindent\textbf{Declaration of competing interest.}
The authors declare that they have no known competing financial
interests or personal relationships that could have appeared to
influence the work reported in this paper.

\medskip\noindent\textbf{Data availability.}
No data sets were generated or analyzed in this work.

\medskip\noindent\textbf{Declaration of generative AI and AI-assisted
technologies in the manuscript preparation process.}
The authors used Google Gemini and ChatGPT (OpenAI)  for the literature search, for drafting and checking proofs,
examples and parts of the text, and for improving the language and
readability of the paper.
The authors reviewed and edited the content as needed and take full
responsibility for the content of this paper.

\medskip\noindent\textbf{Acknowledgment.}
The first author's work was supported in part by JSPS KAKENHI Grant
Number JP23K10980.
He also acknowledges access to OpenAI models through the ChatGPT for
Academic Researchers program.

\setlength{\bibsep}{3pt plus 1pt minus 1pt}

\end{document}